\pdfoutput=1
\documentclass[letterpaper]{article} 
\usepackage{aaai2027}  
\usepackage[hyphens]{url}  
\usepackage{graphicx} 
\usepackage{natbib}  
\usepackage{caption} 
\usepackage{algorithm}
\usepackage{algorithmic}
\usepackage{amsmath}
\usepackage{amssymb}
\usepackage{amsthm}
\usepackage{bm}
\usepackage{booktabs}
\usepackage{array}
\graphicspath{{figures/}}

\newcolumntype{L}[1]{>{\raggedright\arraybackslash}p{#1}}

\newcommand{\x}{\bm{x}}
\newcommand{\y}{\bm{y}}
\newcommand{\rv}{\bm{r}}
\newcommand{\vv}{\bm{v}}
\newcommand{\gp}{\mathrm{gap}}
\newcommand{\popt}{\pi^{\mathrm{opt}}}
\newcommand{\pS}{\pi^{\mathrm{S}}}
\newcommand{\pH}{\pi^{\mathrm{H}}}
\DeclareMathOperator*{\argmax}{arg\,max}
\DeclareMathOperator*{\argmin}{arg\,min}

\theoremstyle{plain}
\newtheorem{theorem}{Theorem}[section]
\newtheorem{proposition}[theorem]{Proposition}
\newtheorem{lemma}[theorem]{Lemma}
\newtheorem{corollary}[theorem]{Corollary}
\theoremstyle{definition}
\newtheorem{definition}[theorem]{Definition}
\newtheorem{example}[theorem]{Example}

\title{Strongly Polynomial Multi-Switch Policy Iteration via Cycle Gating}
\author{
    Xinyu Qiao\textsuperscript{\rm 1},
    Jia Xu\textsuperscript{\rm 1},
    Xue Wang\textsuperscript{\rm 2},
    Tao Yao\textsuperscript{\rm 1}\corresponding
}
\affiliations{
    \textsuperscript{\rm 1}Shanghai Jiao Tong University, Shanghai, China\\
    \textsuperscript{\rm 2}Meta, Menlo Park, CA, USA\\
    \{qxinyu25, jiaxu02, taoyao\}@sjtu.edu.cn, xuewang0725@meta.com
}

\begin{document}

\maketitle

\begin{abstract}
On deterministic Markov decision processes (MDPs), maximum-gain policy iteration has a strongly polynomial iteration bound independent of the discounts, but switches only one state at a time. Howard's rule switches every improvable state and can take exponentially many iterations. We show how to combine switches while retaining a discount-independent bound. An extra switch can divert the policy away from the maximum-gain action after a single visit, even when that action alone would close a cycle. Our rule accepts extra switches only if every newly created cycle contains the state of the maximum-gain action. For $n$ states and $m$ actions, the rule reaches an optimal policy within $O(n^5m^3\log^2 n)$ iterations under action-dependent discounts and $O(n^3m^2\log^2 n)$ under a uniform discount. Each iteration uses $O(m+n^2)$ arithmetic operations. Under a uniform discount, a second certificate gives gated Howard policy iteration a strongly polynomial bound whenever the reciprocal of its threshold is polynomial in $n$ and $m$. Experiments in exact arithmetic measure how many updates the rule saves and how much time its cycle tests take.
\end{abstract}

\section{Introduction}\label{sec:intro}
Policy iteration (PI) solves a finite Markov decision process (MDP) by alternating policy evaluation with an improvement step that switches states to actions of positive gain~\citep{howard1960dynamic}. Howard's rule switches every improvable state, whereas the simplex method with the maximum-gain rule, also called Dantzig's rule and here single-switch PI, switches one state per iteration. We study deterministic MDPs~\citep{madani2002policy,post2015simplex}, in which every action leads to a single successor state. An instance is thus a discounted dynamic program on a directed multigraph whose arcs are the actions, and action-dependent discounts can encode actions of different durations.

On this class, \citet{post2015simplex} proved that the maximum-gain rule is strongly polynomial, with iteration bounds that do not depend on the discounts, and \citet{hansen2014dantzig} sharpened their uniform-discount bound. \citet{zhong2026policy} recently proved that Howard's rule can need exponentially many iterations, already with a uniform discount and at most two actions per state, and attributed this gap to simultaneous selfish updates. Freezing PI~\citep{madani2002policy} switches several states per iteration under a phase schedule and is strongly polynomial under a uniform discount, but its analysis for action-dependent discounts depends on the input magnitudes. Can a stationary rule switch several states in one iteration and keep a discount-independent strongly polynomial bound?

The analysis of \citet{post2015simplex} measures the progress of an iteration by the discounted number of times, called flux, that the new policy uses the maximum-gain action. When this action closes a cycle $C$, its flux from its source state is $1/(1-\gamma_C)$, where $\gamma_C$ is the product of the discounts on $C$. The remaining improvement carries the same factor, so the factor cancels. A simultaneous switch at another state can close a different cycle and leave the maximum-gain action on a path, where its flux is one. Example~\ref{prop:need} shows that this progress can then drop by a factor of order $1/(1-\gamma)$.

\begin{figure}[t]
\centering
\includegraphics{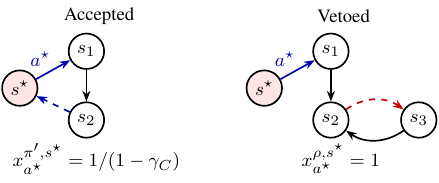}
\caption{Left: in the accepted policy $\pi'$, every lap of the new cycle uses the anchor. Right: in the candidate $\rho$, the path from $s^\star$ uses the anchor once and then enters a new cycle on $s_2$ and $s_3$ that avoids $s^\star$, so the gate vetoes the switch of $s_2$ to $s_3$ that would close this cycle.}
\label{fig:gate}
\end{figure}

A sufficient condition for this cancellation is that every new cycle contain the maximum-gain action. The cycle-veto anchored rule takes the maximum-gain switch, the anchor, adds the other improving switches in order of their gains, and vetoes a switch whenever the enlarged update would create a cycle that avoids the anchor state (Figure~\ref{fig:gate}). The rule is stationary and memoryless, because its update depends only on the current policy and on fixed orders for breaking ties.

\textbf{Contributions.} Our results are as follows.
\begin{itemize}
\item \textbf{A strongly polynomial multi-switch rule.} We prove that the anchored rule reaches an optimal policy within $O(n^5m^3\log^2 n)$ iterations, and within $O(n^3m^2\log^2n)$ under a uniform discount, with $O(m+n^2)$ arithmetic operations per iteration (Theorem~\ref{thm:main}). To our knowledge, this is the first discount-independent strongly polynomial guarantee for a stationary PI rule that can switch several states per iteration on deterministic MDPs with action-dependent discounts. On the instances of \citet{zhong2026policy}, which have at most $2n$ actions, our bound gives $O(n^5\log^2n)$ iterations against $\exp(\Omega(n))$ for Howard's rule. This compares an upper bound with a lower bound and does not show that gating is necessary.
\item \textbf{A proof interface.} Every admissible step, which switches to positive-gain actions including a maximum-gain one, raises the total value by at least the maximum gain, and a certificate is needed only when the step creates a cycle. The anchored certificate makes the discount factor of the new cycle cancel at the anchor. An aggregate certificate yields gated Howard PI with $O(n^3m^2\log^2n/\theta)$ iterations under a uniform discount.
\item \textbf{Separations and measurements.} On two families the anchored rule needs one iteration while single-switch PI and Howard's rule need about $n/2$. On the paired random instances at $n=32$, its median count stays at eight as discounts approach one. Across the timed families, the gate takes $8.6\%$ to $41.6\%$ of anchored running time. A multi-ring family shows that the anchored rule can also need more iterations than Howard's rule.
\end{itemize}
Omitted proofs and constructions are in the technical appendix.

\section{Preliminaries}\label{sec:setup}
\textbf{Deterministic MDPs.} The state set is $[n]=\{1,\dots,n\}$. Every state $s$ has a finite nonempty set $A_s$ of actions. The sets $A_s$ are pairwise disjoint, so every action has a unique source state, and $m=\sum_s|A_s|$ is the total number of actions. An action $a$ has a rational reward $r_a$, a rational discount $\gamma_a\in[0,1)$ and a successor state $\sigma(a)$. Several actions may share a source and a successor and differ in reward or discount. We speak of action-dependent discounts in general and of a uniform discount when $\gamma_a=\gamma$ for all $a$. In the terminology of \citet{madani2002policy}, the action-dependent model is the class MDP(2). An algorithm is strongly polynomial if its number of arithmetic operations and comparisons is polynomial in $n$ and $m$ and all numbers it computes have bit length polynomial in the input length. Policy evaluation and gain computation use rationals of polynomial bit length (Appendix~A), as do sums of at most $n$ gains in the aggregate certificate. Bounds with a factor $\log n$ assume $n\ge2$. For $n=1$, every action is a self-loop with the fixed value $r_a/(1-\gamma_a)$, so every switch strictly increases the value and at most $m-1$ iterations occur.

\textbf{Policies, values and gains.} A policy $\pi$ selects an action $\pi(s)\in A_s$ at every state. Its policy graph has the arc from $s$ to $\sigma(\pi(s))$ for every state $s$, so every state has exactly one outgoing arc. The value vector $\vv_\pi$ is the unique solution of
\begin{align}
\vv_\pi(s)=r_{\pi(s)}+\gamma_{\pi(s)}\,\vv_\pi\bigl(\sigma(\pi(s))\bigr),\quad s\in[n].
\end{align}
Equivalently $\vv_\pi=(I-\Gamma_\pi P_\pi)^{-1}\rv_\pi$, where $P_\pi(s,u)$ is $1$ if $u=\sigma(\pi(s))$ and $0$ otherwise, $\Gamma_\pi=\operatorname{diag}(\gamma_{\pi(s)})$ and $\rv_\pi=(r_{\pi(s)})_s$. The gain of an action $a\in A_s$ is
\begin{align}
r^\pi_a=r_a+\gamma_a\,\vv_\pi(\sigma(a))-\vv_\pi(s),
\end{align}
and $\Delta(\pi)=\max_a r^\pi_a$. Selected actions have gain zero, so $\Delta(\pi)\ge0$, and $\pi$ is optimal if and only if $\Delta(\pi)=0$~\citep{howard1960dynamic,post2015simplex}. A state is improvable if one of its actions has positive gain. We fix total orders on the states and on the actions, and we break all ties by these orders.

\textbf{Cycles.} Since every state has one outgoing arc in the policy graph, the cycles of this graph are vertex-disjoint, and every state lies on a cycle or on a path into one. We identify a cycle with its set of actions, write $\mathcal C(\pi)$ for the cycles of $\pi$, and call $\mathcal N(\pi',\pi)=\mathcal C(\pi')\setminus\mathcal C(\pi)$ the cycles of $\pi'$ that are new relative to $\pi$. A selected action is a cycle action if its source lies on a cycle and a path action otherwise. The number of path actions plus the number of cycles is at most $n$. For a cycle $C$ let $\gamma_C=\prod_{a\in C}\gamma_a$ and $\delta_C=\min_{a\in C}\gamma_a$. For a discount value $\delta$, a $\delta$-cycle is a cycle with $\delta_C=\delta$. For a set $F$ of state--action pairs with at most one pair per state, $\pi[F]$ is the policy obtained from $\pi$ by applying all pairs of $F$.

\textbf{Flux.} For a state $q$, the vector $\y^{\pi,q}=(I-P_\pi^\top\Gamma_\pi)^{-1}\bm e_q$ is the discounted occupancy of the states when one unit of mass starts at $q$ and follows $\pi$. The flux of an action is the discounted number of times it is used, $x^{\pi,q}_{\pi(s)}=y^{\pi,q}_s$ for selected actions and $x^{\pi,q}_a=0$ otherwise. The aggregate flux is $\x^\pi=\sum_q\x^{\pi,q}$, and the total path flux is the sum of $x^\pi_a$ over the path actions $a$ of $\pi$. The total value is $V(\pi)=\sum_s\vv_\pi(s)=\sum_ar_ax^\pi_a$. We fix an optimal policy $\popt$ and write $\gp(\pi)=V(\popt)-V(\pi)$. The following facts are due to \citet{post2015simplex}, and Appendix~A proves them.

\begin{lemma}[Monotonicity]\label{lem:mono}
If $\pi'$ switches some states of $\pi$ to actions with nonnegative gains under $\pi$, then $\vv_{\pi'}(s)\ge\vv_\pi(s)$ for every state $s$.
\end{lemma}

\begin{lemma}[Gain identity]\label{lem:gainid}
For all policies $\pi,\pi'$ and every state $q$, $\sum_a r^\pi_a x^{\pi',q}_a=\vv_{\pi'}(q)-\vv_\pi(q)$. Summing over $q$ gives $\sum_a r^\pi_a x^{\pi'}_a=V(\pi')-V(\pi)$.
\end{lemma}

\begin{lemma}[Flux bounds]\label{lem:flow}
Let $\pi$ be a policy. (i) Every path action $a$ of $\pi$ has $1\le x^\pi_a\le n$, so the path actions of $\pi$ carry total flux at most $n^2$. (ii) If $q$ lies on a cycle $C$ of $\pi$, then $x^{\pi,q}_{\pi(q)}=1/(1-\gamma_C)$, every $b\in C$ has $\gamma_C/(1-\gamma_C)\le x^{\pi,q}_b\le1/(1-\gamma_C)$, and $1/(n(1-\delta_C))\le1/(1-\gamma_C)\le1/(1-\delta_C)$. (iii) Under a uniform discount $\gamma$, $\sum_ax^\pi_a=n/(1-\gamma)$ and every cycle action $a$ of $\pi$ has $x^\pi_a\ge1/(1-\gamma)$.
\end{lemma}

\section{The Cycle-Veto Anchored Rule}\label{sec:anchored}
At a non-optimal policy $\pi$, the anchor is the tie-broken maximum-gain action $a^\star\in A_{s^\star}$, and $s^\star$ is the anchor state. Algorithm~\ref{alg:anchored} states the rule as pseudocode.

\begin{definition}[Cycle-veto anchored rule]\label{def:anchored}
Start with the flip set $F=\{(s^\star,a^\star)\}$ and process the other improvable states in nonincreasing order of their best gains. For such a state $s$ with tie-broken best action $a_s$, add $(s,a_s)$ to $F$ if every cycle in $\mathcal N(\pi[F\cup\{(s,a_s)\}],\pi)$ contains $s^\star$, and keep $F$ otherwise. The next policy is $\pi[F]$.
\end{definition}

\begin{algorithm}[t]
\caption{Cycle-Veto Anchored Block PI}
\label{alg:anchored}
\begin{algorithmic}
\STATE \textbf{Input:} initial policy $\pi$
\LOOP
  \STATE compute $\vv_\pi$ and all gains $r^\pi_a$
  \IF{$\Delta(\pi)=0$} \STATE \textbf{return} $\pi$ \ENDIF
  \STATE $a^\star\gets\argmax_a r^\pi_a$ and let $s^\star$ be its source
  \STATE $F\gets\{(s^\star,a^\star)\}$
  \FOR{improvable $s\ne s^\star$ in order of decreasing best gain}
    \STATE $a_s\gets\argmax_{a\in A_s}r^\pi_a$
    \STATE $\rho\gets\pi[F\cup\{(s,a_s)\}]$
    \IF{every $C\in\mathcal N(\rho,\pi)$ contains $s^\star$}
      \STATE $F\gets F\cup\{(s,a_s)\}$
    \ENDIF
  \ENDFOR
  \STATE $\pi\gets\pi[F]$
\ENDLOOP
\end{algorithmic}
\end{algorithm}

\textbf{Cost of an iteration.} Evaluating a policy solves each cycle and substitutes back along the trees that lead into it, which takes $O(n)$ arithmetic operations. All gains take $O(m)$ operations and sorting the candidates takes $O(n\log n)$. Each of the at most $n-1$ cycle tests compares two policy graphs in $O(n)$ time. An iteration therefore costs $O(m+n^2)$ operations, whereas single-switch PI and Howard's rule need $O(m+n)$ operations per iteration.

\textbf{Order of the candidates.} The analysis uses only the anchor. Every processing order of the other candidates satisfies the guarantees below, so the gain order is a heuristic for large blocks. Keeping only the anchor gives single-switch PI.

\textbf{One gate decision.} In the three-state example of Appendix~D.2, the anchor is the action from $s_2$ to $s_0$, whose gain is $3/2$. The switch of $s_0$ to $s_2$ has gain $3/4$ and closes a cycle through $s_2$, so the gate accepts it. The self-loop at $s_1$ has gain $1/2$ and would create a second new cycle that avoids $s_2$, so the gate vetoes it. The resulting policy is optimal.

\begin{lemma}[Anchored cycles]\label{lem:I1I2}
Every iteration of the anchored rule creates at most one new cycle, and such a cycle contains $s^\star$ and $a^\star$.
\end{lemma}
\begin{proof}
Switching $s^\star$ alone creates at most one new cycle, and that cycle passes through $s^\star$. A candidate enters $F$ only if the enlarged flip set passes the test, and a rejected candidate leaves $F$ unchanged, so the final flip set passes it. The new policy selects $a^\star$ at $s^\star$, so every new cycle contains $a^\star$, and since the cycles of a policy graph are vertex-disjoint, at most one of them contains $s^\star$.
\end{proof}

\begin{proposition}[Separations]\label{prop:sep}
All three families below start from a fixed initial policy. (i) For every $n\ge2$ and all uniform or action-dependent discounts, there is an instance with $n$ states on which the anchored rule needs one iteration and single-switch PI needs $n-1$. (ii) For every even $n\ge4$ there is an instance with $n$ states, two actions per state and the uniform discount $1-1/n$, on which the anchored rule, single-switch PI and Howard's rule need $1$, $n/2$ and $n/2+1$ iterations. (iii) For every even $n\ge6$ there is an instance with $n$ states and all action discounts in $[1/3,2/3]$, on which these rules need $1$, $n/2+1$ and $n/2$ iterations.
\end{proposition}

In family (i), every state $s_i$ with $i<n$ has a reward-$0$ self-loop and a reward-$1$ action into a state $s_n$ whose only action is a reward-$1$ self-loop. In families (ii) and (iii), Howard's rule adopts self-loops that look profitable at the start and abandons them one per iteration, while the anchored rule vetoes them in its first iteration. Appendix~D gives the proofs.

\section{Certificate Interface and Iteration Bounds}\label{sec:interface}
\subsection{Admissible Steps and Cycle Certificates}\label{sec:certs}
\begin{definition}[Admissible steps and certificates]\label{def:props}
A step from a non-optimal policy $\pi$ to $\pi'=\pi[F]$ is \emph{admissible} if every pair $(s,a)\in F$ has $r^\pi_a>0$ and $F$ contains a pair $(s^\star,a^\star)$ with $r^\pi_{a^\star}=\Delta(\pi)$. An \emph{admissible run} takes such steps until no positive gain remains. An admissible step satisfies
\begin{itemize}
\item \textbf{(P2)}, the anchored certificate, if every cycle in $\mathcal N(\pi',\pi)$ contains $s^\star$,
\item \textbf{(P2$'$)} with threshold $\theta\in(0,1]$, the aggregate certificate, if $\mathcal N(\pi',\pi)=\varnothing$ or $M(\pi',\pi)\ge\theta\,\Delta(\pi)$. Here the new-cycle mass $M(\pi',\pi)$ is the sum of $r^\pi_a$ over the pairs $(s,a)\in F$ with $a$ on a cycle in $\mathcal N(\pi',\pi)$.
\end{itemize}
\end{definition}

Admissibility alone already implies the following lower bound on the progress of a step, which we call (P1).

\begin{lemma}[Progress (P1)]\label{lem:step}
Every admissible step satisfies $V(\pi')-V(\pi)\ge\Delta(\pi)$.
\end{lemma}
\begin{proof}
By Lemma~\ref{lem:gainid}, $V(\pi')-V(\pi)=\sum_ar^\pi_ax^{\pi'}_a$. Unselected actions carry no flux, and the actions that $\pi'$ keeps from $\pi$ have gain zero. Every switched action has positive gain and flux at least one, and the anchor contributes $\Delta(\pi)\,x^{\pi'}_{a^\star}\ge\Delta(\pi)$.
\end{proof}

Property (P2) implies (P2$'$) with $\theta=1$, because an anchored new cycle contains $a^\star$ and then $M(\pi',\pi)\ge\Delta(\pi)$. The converse fails, since (P2$'$) allows several new cycles, none of which needs to contain $s^\star$.

\begin{theorem}[Interface]\label{thm:interface}
Consider an admissible run on an instance with $n\ge2$ states. The following bounds do not depend on the discounts or on the input magnitudes.
\begin{itemize}
\item[(a)] If every step satisfies (P2), the run reaches an optimal policy within $O(n^3m^2\log^2n)$ iterations under a uniform discount and within $O(n^5m^3\log^2n)$ iterations under action-dependent discounts.
\item[(b)] If every step satisfies (P2$'$) with threshold $\theta$, the run reaches an optimal policy under a uniform discount within $O(n^3m^2\log^2n/\theta)$ iterations.
\end{itemize}
\end{theorem}

\begin{theorem}[Anchored rule]\label{thm:main}
Let $n\ge2$. The cycle-veto anchored rule uses $O(m+n^2)$ arithmetic operations per iteration and reaches an optimal policy within $O(n^5m^3\log^2n)$ iterations under action-dependent discounts and within $O(n^3m^2\log^2n)$ iterations under a uniform discount, independently of the discounts and the input magnitudes.
\end{theorem}
\begin{proof}
Every anchored step is admissible and satisfies (P2) by Lemma~\ref{lem:I1I2}. Theorem~\ref{thm:interface}(a) bounds the number of iterations, and Section~\ref{sec:anchored} bounds the cost of an iteration.
\end{proof}

\begin{figure}[t]
\centering
\includegraphics{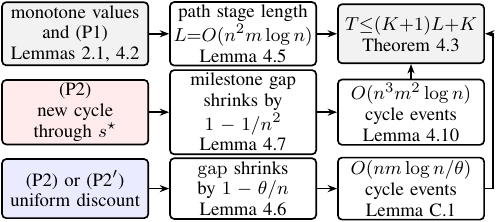}
\caption{Structure of the proof of Theorem~\ref{thm:interface}. Admissibility gives (P1) and componentwise monotonicity, which bound the length of a path stage by $L$. The certificates bound the number $K$ of cycle events, per discount class under (P2) and globally under a uniform discount. Lemma~\ref{lem:count} is the case $\theta=1$ of Lemma~C.1.}
\label{fig:roadmap}
\end{figure}

\subsection{Proof of the Interface Theorem}\label{sec:count}
\textbf{Roadmap.} A run alternates \emph{path stages}, maximal stretches of iterations that create no new cycle, with \emph{cycle events}, iterations that create at least one new cycle. If $L$ bounds the length of a path stage and $K$ the number of cycle events, the run has at most $(K+1)L+K$ iterations (Figure~\ref{fig:roadmap}). Lemma~\ref{lem:pathstage} bounds $L$ using (P1) and componentwise monotonicity, and the certificates bound $K$. Under (P2), the new cycle $C$ of an event contains the anchor state, and we call the event a \emph{$\delta$-event anchored at $s^\star$} when $\delta_C=\delta$. The \emph{milestone} of a state $s$ in class $\delta$ is its value in the last policy of the run in which $s$ lies on a $\delta$-cycle. Every $\delta$-event anchored at $s$ moves the value of $s$ a fixed fraction of the way to this milestone (Lemma~\ref{lem:milestone}), and after polynomially many such events some action is excluded from all later $\delta$-cycles (Lemma~\ref{lem:count2}).

\begin{lemma}[Path stages]\label{lem:pathstage}
In every admissible run, at most $O(n^2m\log n)$ iterations pass before a new cycle is created or an optimal policy is reached.
\end{lemma}
\begin{proof}[Proof overview]
Let $\bar\pi$ be the last policy of the current stage. Every cycle of $\bar\pi$ is a cycle of the current policy $\pi$, so only path actions of $\bar\pi$ contribute to $V(\bar\pi)-V(\pi)=\sum_ar^\pi_ax^{\bar\pi}_a$. Their total flux is at most $n^2$ and their gains are at most $\Delta(\pi)$, so Lemma~\ref{lem:step} shrinks $V(\bar\pi)-V(\pi)$ by the factor $1-1/n^2$ in every iteration. Grouping this difference by the path actions and cycles of $\pi$, Appendix~B.1 shows that within $O(n^2\log n)$ iterations the run ends, a path action disappears for the rest of the stage or a cycle breaks. At most $m$ actions disappear and at most $n$ cycles break.
\end{proof}

\begin{lemma}[Mass contraction]\label{lem:massmain}
Under a uniform discount $\gamma$, every admissible step with new-cycle mass $M=M(\pi',\pi)$ satisfies $\gp(\pi')\le\bigl(1-M/(n\Delta(\pi))\bigr)\gp(\pi)$.
\end{lemma}
\begin{proof}
A switched action on a new cycle is a cycle action of $\pi'$, so its aggregate flux is at least $1/(1-\gamma)$ by Lemma~\ref{lem:flow}(iii). The other terms of the gain identity are nonnegative, hence $V(\pi')-V(\pi)\ge M/(1-\gamma)$. All gains under $\pi$ are at most $\Delta(\pi)$ and the total flux of $\popt$ is $n/(1-\gamma)$, so $\gp(\pi)=\sum_ar^\pi_ax^{\popt}_a\le n\Delta(\pi)/(1-\gamma)$. Substituting $1/(1-\gamma)\ge\gp(\pi)/(n\Delta(\pi))$ gives $V(\pi')-V(\pi)\ge M\gp(\pi)/(n\Delta(\pi))$. The claim follows from $\gp(\pi')=\gp(\pi)-(V(\pi')-V(\pi))$.
\end{proof}

\begin{lemma}[Anchored milestone]\label{lem:milestone}
Let $\pi\to\pi'$ be an admissible step that satisfies (P2) and creates a $\delta$-cycle, and let $\pi''$ be the last policy of the run in which $s^\star$ lies on a $\delta$-cycle. Then
\begin{align}
\vv_{\pi''}(s^\star)-\vv_{\pi'}(s^\star)\le\Bigl(1-\frac1{n^2}\Bigr)\bigl(\vv_{\pi''}(s^\star)-\vv_\pi(s^\star)\bigr).
\end{align}
\end{lemma}
\begin{proof}
Write $s=s^\star$. Under $\pi''$, the occupancy from $s$ stays on the $\delta$-cycle through $s$. This cycle has at most $n$ actions, each with flux at most $1/(1-\delta)$ from $s$ by Lemma~\ref{lem:flow}(ii). All gains under $\pi$ are at most $\Delta(\pi)$, so the gain identity from $s$ gives $\vv_{\pi''}(s)-\vv_\pi(s)\le n\Delta(\pi)/(1-\delta)$. Under $\pi'$, (P2) places $a^\star$ on the new $\delta$-cycle $C$ through $s$, where its flux from $s$ is $1/(1-\gamma_C)\ge1/(n(1-\delta))$. The other switched gains are positive, so $\vv_{\pi'}(s)-\vv_\pi(s)\ge\Delta(\pi)/(n(1-\delta))\ge(\vv_{\pi''}(s)-\vv_\pi(s))/n^2$. The claim follows by subtracting this bound from $\vv_{\pi''}(s)-\vv_\pi(s)$.
\end{proof}

The factor $1/(1-\delta)$ appears in both estimates and cancels, which is why the bounds do not depend on the discounts. An extra switch that closes a cycle elsewhere destroys the lower estimate, as the next example shows.

\begin{figure}[t]
\centering
\includegraphics{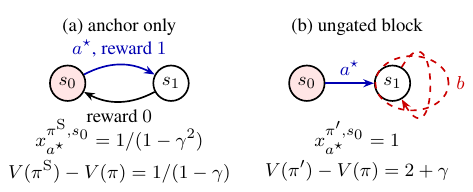}
\caption{The instance of Example~\ref{prop:need} with uniform discount $\gamma$. (a) The anchor $a^\star$ alone closes a cycle through $s_0$, and the resulting policy is optimal. (b) Switching $s_1$ to its self-loop $b$ with reward $1-\gamma$ as well creates a new cycle that avoids $s_0$, marked by the dashed ellipse, and the increase of the total value drops from $1/(1-\gamma)$ to $2+\gamma$.}
\label{fig:need}
\end{figure}

\begin{example}[Progress loss without a certificate]\label{prop:need}
Let the uniform discount be $\gamma\in[2/3,1)$. In the instance of Figure~\ref{fig:need}, the state $s_0$ has a self-loop with reward $0$ and the action $a^\star$ to $s_1$ with reward $1$, and $s_1$ has an action to $s_0$ with reward $0$ and a self-loop $b$ with reward $1-\gamma$. The policy $\pi$ that selects both reward-$0$ actions has value zero, and its maximum-gain action is $a^\star$, with gain $1$. Switching $s_0$ alone gives the optimal policy $\pS$ with $V(\pS)-V(\pi)=1/(1-\gamma)$. Switching $s_1$ to $b$ as well is admissible, creates the single new cycle $\{b\}$, which avoids $s_0$, and gives a policy $\pi'$ that is not optimal and has $V(\pi')-V(\pi)=2+\gamma$.
\end{example}

Appendix~D verifies the example. The anchored certificate vetoes the switch of $s_1$, and so does the aggregate certificate for every $\theta>1-\gamma$, since $b$ has gain $1-\gamma$. With the switch, the anchor ends on a path and is used once, and the increase of the total value shrinks by the factor $(2+\gamma)(1-\gamma)\le3(1-\gamma)$. The example concerns a single iteration, since $\pi'$ reaches the optimum in the next one, and it shows which estimate fails. Without (P2), admissibility bounds $\vv_{\pi'}(s^\star)-\vv_\pi(s^\star)$ from below only by $\Delta(\pi)$, and the contraction factor of Lemma~\ref{lem:milestone} degrades to $1-(1-\delta)/n$, which depends on the discount.

\begin{lemma}[Cycle events, uniform discount]\label{lem:count}
Under a uniform discount, every admissible run that satisfies (P2) has $O(nm\log n)$ cycle events in total.
\end{lemma}
\begin{proof}[Proof overview]
By (P2), every cycle event has $M\ge\Delta(\pi)$, so Lemma~\ref{lem:massmain} shrinks $\gp$ by the factor $1-1/n$, and Lemma~\ref{lem:step} keeps $\gp$ nonincreasing in between. The gains under $\popt$ are nonpositive, so $\gp(\rho)=-\sum_ar^{\popt}_ax^\rho_a$ is a sum of at most $n$ nonnegative terms, one for each action selected by $\rho$. One of these actions carries at least $\gp(\rho)/n$. After $O(n\log n)$ cycle events the gap is too small for this action to appear again, on a path if it was a path action of $\rho$ and on a cycle if it was a cycle action. Every action can be excluded at most twice. Appendix~B.2 gives the details.
\end{proof}

\begin{lemma}[Cycle events per discount class]\label{lem:count2}
For every value $\delta$, an admissible run that satisfies (P2) has $O(n^3m\log n)$ $\delta$-events. Since $\delta$ takes at most $m$ values, the run has $O(n^3m^2\log n)$ cycle events.
\end{lemma}
\begin{proof}[Proof overview]
Set $J=2+\lceil\log_{n^2/(n^2-1)}n^5\rceil=O(n^2\log n)$. Among any $n(J-1)+1$ $\delta$-events, some state $s$ anchors $J$ of them. Let $\pi$ follow the first of these $J$ events, let $\hat\pi$ precede the last and $\pi'$ follow it, and let $\pi''$ be the last policy of the run with $s$ on a $\delta$-cycle, so that the run contains these policies in the order
\begin{align}\label{eq:timeline}
\pi,\ \ldots,\ \hat\pi,\ \pi',\ \ldots,\ \pi'',
\end{align}
where $\pi''=\pi'$ is possible, and $s$ lies on a $\delta$-cycle $C$ of $\pi$. Let $D=\vv_{\pi''}(s)-\vv_{\hat\pi}(s)$. Lemma~\ref{lem:milestone} for the $J-2$ events in between, together with Lemma~\ref{lem:mono}, gives $D\le n^{-5}\bigl(\vv_{\pi''}(s)-\vv_\pi(s)\bigr)$. Since $\pi''$ is not earlier than $\pi'$, monotonicity gives $\vv_{\pi'}(s)-\vv_{\hat\pi}(s)\le D$, and the positive anchor gain at the last event makes $D>0$. The old cycle $C$ must account for this much larger earlier gap. The gain identity from $s$ therefore forces some action of $C$ to have a large negative gain under $\hat\pi$. If that action reappeared on a $\delta$-cycle, repeated visits from its source would make its loss exceed the combined gains of the other cycle actions. The source value would then fall below its value under $\hat\pi$, contradicting monotonicity. This excludes the action from later cycles of this class, not from paths. At most $m$ actions can be excluded in this way. Appendix~B.3 gives the inequalities.
\end{proof}

\begin{proof}[Proof of Theorem~\ref{thm:interface}]
A run alternates path stages of length $L=O(n^2m\log n)$ (Lemma~\ref{lem:pathstage}) with $K$ cycle events, so it has at most $(K+1)L+K$ iterations. For part (a), $K=O(nm\log n)$ under a uniform discount by Lemma~\ref{lem:count}, and $K=O(n^3m^2\log n)$ under action-dependent discounts by Lemma~\ref{lem:count2}. For part (b), Lemma~\ref{lem:massmain} makes every cycle event a contraction of $\gp$ by the factor $1-\theta/n$, and the argument of Lemma~\ref{lem:count} gives $K=O((nm/\theta)\log n)$ (Appendix~C). The discount factors cancel in every ratio that these lemmas use, so no bound depends on them.
\end{proof}

\textbf{Inherited and new steps.} The gain identity, the flux bounds, the path-stage analysis and the milestone and elimination framework are due to \citet{post2015simplex}. Two of their steps need no cycle certificate. During a path stage, (P1) contracts the total-value gap to the last policy of the stage, and componentwise monotonicity (Lemma~\ref{lem:mono}) rules out the return of an eliminated path action or cycle within that stage. Their analysis uses the single-switch property in the uniform gap contraction and in the milestone lower bound, where a new cycle must carry the maximum-gain action. An arbitrary extra switch breaks this, as Example~\ref{prop:need} shows, and (P2) restores it. The class elimination of Lemma~\ref{lem:count2} still holds with extra switches, because their gains are positive and values are monotone. The aggregate certificate and Theorem~\ref{thm:interface}(b) have no single-switch counterpart.

\section{Gated Howard Policy Iteration}\label{sec:gh}
Howard's update $\pH$ switches every improvable state to its tie-broken best action. It is admissible and therefore satisfies (P1), but the mass of its new cycles is not controlled. The next rule keeps the full update whenever this mass is certified.

\begin{definition}[Gated Howard PI, $\mathrm{GH}_\theta$]\label{def:gh}
Fix $\theta\in(0,1]$. At a non-optimal policy $\pi$, set $\pi'=\pH$ if $\mathcal N(\pH,\pi)=\varnothing$ or $M(\pH,\pi)\ge\theta\,\Delta(\pi)$, and set $\pi'=\pi[\{(s^\star,a^\star)\}]$ otherwise.
\end{definition}

\begin{theorem}[Gated Howard]\label{thm:gh}
Let $n\ge2$. Under a uniform discount, $\mathrm{GH}_\theta$ reaches an optimal policy within $O(n^3m^2\log^2n/\theta)$ iterations, independently of the discount. It is strongly polynomial whenever $1/\theta\le\mathrm{poly}(n,m)$.
\end{theorem}
\begin{proof}
Both branches are admissible. The fallback switches only $s^\star$, so any new cycle contains $a^\star$ and has mass at least $\Delta(\pi)\ge\theta\Delta(\pi)$, and the full branch satisfies (P2$'$) by definition. Hence Theorem~\ref{thm:interface}(b) applies to every run of $\mathrm{GH}_\theta$.
\end{proof}

Lowering $\theta$ admits more full updates and weakens the bound by the factor $1/\theta$. The limit $\theta=0$ is Howard's rule and lies outside the theorem. We use $\theta=1$ below, and Appendix~E reports a sweep over $\theta$.

\begin{figure*}[t]
\centering
\includegraphics[width=\textwidth]{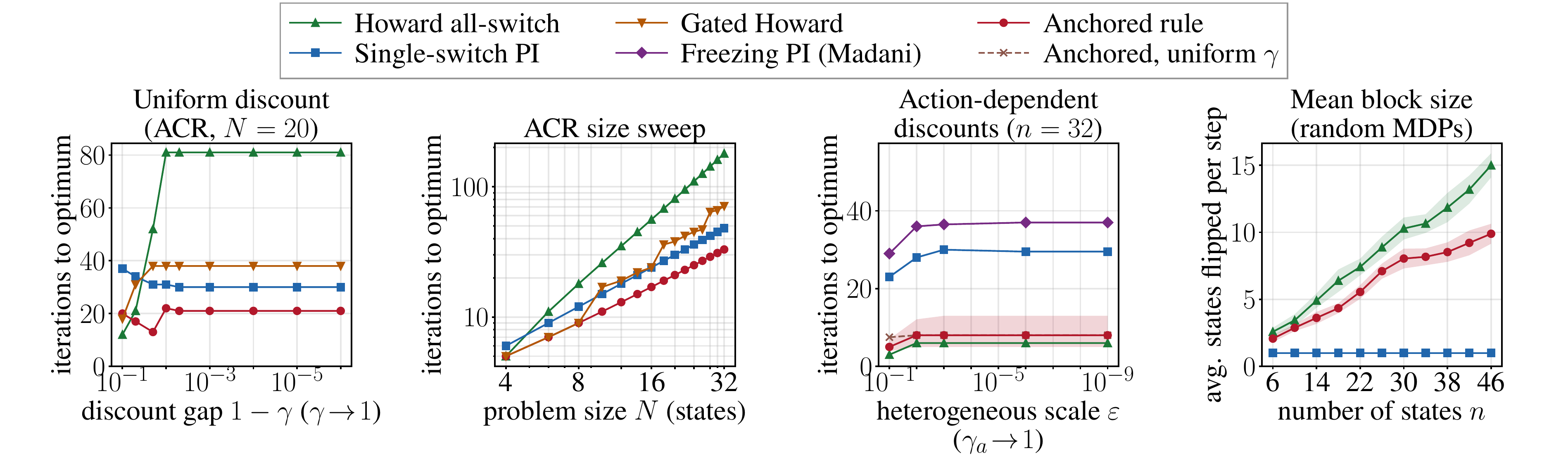}
\caption{Exact-arithmetic experiments, from left to right. First: uniform-discount sweep on the ACR family ($N=20$). Second: ACR size sweep at $\gamma=0.999$. The fitted log--log slopes for Howard, single-switch, anchored and gated Howard are $1.69$, $1.00$, $0.92$ and $1.33$ over the plotted range. Third: median iterations on $50$ paired instances ($n=32$). Shading spans the anchored rule's 10th to 90th percentiles. The uniform control uses $1-\varepsilon$ on the same instances. Fourth: mean block sizes at $\gamma=0.9$, with pointwise $95\%$ normal-approximation intervals over $24$ instances per size.}
\label{fig:exp}
\end{figure*}

\begin{table*}[t]
\centering
{\small
\setlength{\tabcolsep}{4pt}
\begin{tabular}{@{}L{0.30\textwidth}L{0.15\textwidth}L{0.24\textwidth}L{0.24\textwidth}@{}}
\toprule
Rule or method & Update & Uniform discount & Action-dependent discounts\\
\midrule
Two-variables-per-inequality solvers \citep{cohen1991improved,madani2010discounted} & not a PI rule & s.p.\ time & s.p.\ time\\
Freezing PI \citep{madani2002policy} & phased Howard & s.p.\ $O(mn^2\log m)$ time & $O(mn^2\log m\log W)$ time\\
Max-gain single-switch PI \citep{post2015simplex,hansen2014dantzig} & one state & s.p.\ $O(n^2m^2\log^2n)$ it. & s.p.\ $O(n^5m^3\log^2n)$ it.\\
Howard's rule \citep{howard1960dynamic,zhong2026policy} & all improvable states & $\exp(\Omega(n))$ it.\ on some instances & $\exp(\Omega(n))$ it.\ on some instances\\
\midrule
Anchored rule, ours & gated block & s.p.\ $O(n^3m^2\log^2n)$ it. & s.p.\ $O(n^5m^3\log^2n)$ it.\\
Gated Howard $\mathrm{GH}_\theta$, ours & Howard or anchor & $O(n^3m^2\log^2n/\theta)$ it. & open\\
\bottomrule
\end{tabular}}
\caption{Discount-independent bounds for deterministic MDPs. Here s.p.\ means strongly polynomial, it.\ counts iterations, time counts arithmetic operations and $W$ is the largest input magnitude. The single-switch bounds are those of \citet{hansen2014dantzig} for a uniform discount and of \citet{post2015simplex} in general, and \citet{hansen2014dantzig} gain a factor $n$ in the second when all discounts are close enough to one. $\mathrm{GH}_\theta$ is strongly polynomial when $1/\theta\le\mathrm{poly}(n,m)$. Bounds that grow with $1/(1-\gamma)$~\citep{ye2011simplex,scherrer2013improved} are omitted.}
\label{tab:positioning}
\end{table*}

\section{Experiments}\label{sec:exp}
We measure how discount scale affects iteration counts, how many switches the gate accepts and whether the saved updates offset the cost of testing cycles.

\subsection{Experimental Setup}\label{sec:protocol}
All values, gains and cycle tests use exact rational arithmetic in Python, and Appendix~E specifies all instance generators. We compare the anchored rule with max-gain single-switch PI, Howard's rule, $\mathrm{GH}_1$ and, under action-dependent discounts, freezing PI. An iteration is one accepted update, and a run stops when no gain is positive. We test the ACR family of \citet{asadi2025lower} with its prescribed initial policy ($N=2h$, uniform discount), the families of Proposition~\ref{prop:sep}, and a multi-ring control. The ACR lower bound for mean payoff transfers to discounts sufficiently close to one. In the paired discount sweep, each state has three actions with distinct successors, rewards are integers drawn uniformly from $\{-9,\dots,9\}$, and the discounts are $\gamma_a=1-\kappa_a\varepsilon$ with integers $\kappa_a$ drawn uniformly from $\{1,\dots,9\}$. For every $n\in\{8,12,16,24,32\}$ we draw $50$ instances and keep them fixed across $\varepsilon\in\{10^{-1},10^{-2},10^{-3},10^{-6},10^{-9}\}$, so the sweep is paired, and all runs start from the policy that selects the first action of every state.

\subsection{Results}\label{sec:findings}
\textbf{Discount independence.} Under action-dependent discounts, the median anchored count at $n=32$ is $8$ at each tested $\varepsilon$ from $10^{-2}$ to $10^{-9}$ and matches its median under the uniform discount $1-\varepsilon$ on the same instances (Figure~\ref{fig:exp}, third panel). At $\varepsilon=10^{-9}$ its 90th percentile and maximum over the $50$ instances are $13$ and $14$. Single-switch PI uses $3.7$ times as many iterations as the anchored rule, with median $29.5$, freezing PI uses $37$ and Howard's rule uses $6$. On the ACR family with $N=20$, the anchored count is $21$ at all four tested gaps $1-\gamma\le10^{-3}$, while single-switch PI needs $30$, $\mathrm{GH}_1$ needs $38$ and Howard's rule needs $81$ (first panel).

\textbf{Batching and vetoes.} At $n=32$ and $\varepsilon=10^{-9}$, the median of the $50$ instance-level mean block sizes is $8.17$ states. The corresponding medians are $87\%$ for the fraction of multi-switch iterations, $79\%$ for candidate acceptance and $65\%$ for the fraction of iterations with a veto. On random uniform-discount instances the mean block size grows from $2.07$ at $n=6$ to $9.89$ at $n=46$, against $2.58$ to $14.99$ for Howard's rule (fourth panel). On the ACR family the anchored rule needs $N+1$ iterations for every tested $N\in\{4,6,\dots,50\}$, while Howard's rule needs $180$ at $N=32$ and $396$ at $N=50$. Its vetoes reject exactly the cheap self-loops that Howard's rule adopts first and abandons later.

\begin{table}[t]
\centering
{\small
\setlength{\tabcolsep}{2.6pt}
\begin{tabular}{@{}lrrccr@{}}
\toprule
Family & $n$ & inst. & iterations & time (ms) & gate\\
\midrule
ACR & 32 & 1 & 33/48/180 & 73.9/89.6/343.7 & 8.6\%\\
random & 32 & 50 & 8/29.5/6 & 6.83/16.64/3.40 & 16.7\%\\
ring (ii) & 32 & 1 & 1/16/17 & 1.25/4.81/4.88 & 41.6\%\\
chain (iii) & 24 & 4 & 1/13/12 & 0.84/3.22/2.95 & 41.2\%\\
multi-ring & 32 & 16 & 8/24/2 & 3.98/7.73/0.90 & 28.2\%\\
\bottomrule
\end{tabular}}
\caption{Running time with a shared exact evaluator. Each entry lists the anchored rule, single-switch PI and Howard's rule, as medians over $9$ runs per instance and then over the instances. The last column is the median share of the anchored running time spent in the full gate.}
\label{tab:runtime}
\end{table}

\textbf{Running time and the cost of the gate.} With the same exact evaluator, the anchored rule was faster than single-switch PI on all $72$ timed instances (Table~\ref{tab:runtime}). It was faster than Howard's rule on the ACR instance, the ring and all four chains, but slower on $49$ of the $50$ random instances and on all $16$ multi-ring controls. On each multi-ring control, Howard's rule closes eight rings together, whereas the anchored rule can close at most one per iteration. Across the five families, the median gate share ranged from $8.6\%$ to $41.6\%$, excluding sorting. On the random instances, median per-run times for anchored policy evaluation, gain computation and gate construction were $1.08$, $4.31$ and $1.10$~ms (Appendix~F).

\section{Related Work}\label{sec:related}
\textbf{Discount-independent analysis of pivoting rules.} \citet{ye2011simplex} proved that Howard's rule and the simplex method are strongly polynomial for a fixed discount, with bounds that grow with $1/(1-\gamma)$, and \citet{hansen2013strategy} and \citet{scherrer2013improved} extended and sharpened this. \citet{post2015simplex} removed the dependence on the discount for the maximum-gain rule on deterministic MDPs, and \citet{hansen2014dantzig} improved their bounds by a factor $n$, under action-dependent discounts when all discounts are close enough to one (Table~\ref{tab:positioning}). Our uniform-discount bound is thus a factor $n$ weaker than the best single-switch bound. Our certificate extends the single-switch analysis to simultaneous updates. Blackwell-discount analysis instead asks when optimal policies stabilize as the discount approaches one~\citep{grandclement2023blackwell}.

\textbf{Howard's rule and multi-switch rules.} Several PI rules have exponential upper bounds in $n$ and $m$~\citep{mansour1999complexity,gupta2017improved,goenka2026upper}. For deterministic MDPs with fixed-bit-size rewards or just two distinct reward values, \citet{mukherjee2025howard} give a subexponential bound for Howard's rule under an arbitrary uniform discount. Batch-switching PI is a deterministic multi-switch rule with an $O(1.6479^n)$ bound on two-action MDPs with batch size seven~\citep{kalyanakrishnan2016batch}, and randomized variants have exponential bounds on the expected number of iterations~\citep{taraviya2020tighter}. For stochastic transitions, exponential lower bounds cover total and average reward~\citep{fearnley2010exponential} and discounted reward~\citep{hollanders2012complexity}. Some single-switch rules also have exponential lower bounds~\citep{melekopoglou1994complexity}. For deterministic MDPs, \citet{asadi2025lower} proved a quadratic lower bound for Howard's rule and \citet{zhong2026policy} the exponential one. Cycle gating shows that simultaneous updates keep a strongly polynomial bound if they satisfy a checkable condition on new cycles.

\textbf{Freezing policy iteration.} Freezing PI unfreezes one state per phase and runs Howard's rule on the unfrozen states, so every cycle created in a phase contains the most recently unfrozen state~\citep{madani2002policy}. With a shortest-path acceleration it solves deterministic MDPs with a uniform discount in $O(mn^2\log m)$ time, faster than our bound. Its updates depend on a phase counter in addition to the current policy. On MDP(2) its analysis uses the Newton estimate of \citet{radzik1992newton} and gives the weakly polynomial bound $O(mn^2\log m\log W)$, whereas our bound does not depend on $W$. \citet{madani2002policy} saw the order independence of his bound as evidence that unrestricted PI is polynomial on MDP(2), and the lower bound of \citet{zhong2026policy} shows that this expectation fails for Howard's rule.

\textbf{Strongly polynomial solvers.} Each Bellman inequality of a deterministic MDP involves at most two variables~\citep{madani2000complexity}. General two-variable inequality solvers run in strongly polynomial time~\citep{cohen1991improved,hochbaum1994simple}. A uniform discount permits faster specialized algorithms~\citep{andersson2006fast,madani2010discounted}. These algorithms solve the optimization problem, whereas we study the number of iterations of PI rules.

\section{Conclusion}
Cycle gating lets a stationary PI rule switch several states at once without losing its discount-independent, strongly polynomial bound. On the uniform-discount family of \citet{zhong2026policy}, the anchored rule thus takes polynomially many updates where Howard's rule takes exponentially many.

\textbf{Limitations and open problems.} The proof relies on deterministic transitions. The gain identity and value monotonicity carry over to stochastic transitions, but the cycle structure does not, because a state can have several successors under a policy. The experiments use only constructed and random instances, and we have not tested the rule on application data. The aggregate certificate currently covers only a uniform discount. The anchored rule can create only one cycle at a time, a disadvantage on the multi-ring family. Our $\Omega(n)$ lower bound (Appendix~D) leaves a wide gap, and our sweeps cover at most $50$ states apart from a separate $64$-state ring check. Can a different order of the candidates certify larger blocks, and can the size of the blocks sharpen the iteration bound?

\section*{Acknowledgments}
This research was supported by the National Science Foundation (NSF) under grant DMS~1820702 and the National Natural Science Foundation of China (NSFC) under grants W2441021, 72371172, 72342023, and 71929101.

\bibliography{refs}

\clearpage

\appendix
\numberwithin{equation}{section}
\numberwithin{table}{section}

\section{Proofs of the Preliminary Facts}\label{app:prelim}
We include the proofs of Lemmas~\ref{lem:mono} to~\ref{lem:flow}, which follow \citet{post2015simplex}, to keep the paper complete.

\begin{proof}[Proof of Lemma~\ref{lem:mono}]
Let $\bm g=\rv_{\pi'}+\Gamma_{\pi'}P_{\pi'}\vv_\pi-\vv_\pi$. Its entry at $s$ is the gain $r^\pi_{\pi'(s)}$. Subtracting $\vv_\pi$ from both sides of $\vv_{\pi'}=\rv_{\pi'}+\Gamma_{\pi'}P_{\pi'}\vv_{\pi'}$ gives $\vv_{\pi'}-\vv_\pi=\bm g+\Gamma_{\pi'}P_{\pi'}(\vv_{\pi'}-\vv_\pi)$, hence
\begin{align}\label{eq:mono}
\vv_{\pi'}-\vv_\pi=(I-\Gamma_{\pi'}P_{\pi'})^{-1}\bm g=\sum_{k\ge0}(\Gamma_{\pi'}P_{\pi'})^k\bm g.
\end{align}
Every row of $\Gamma_{\pi'}P_{\pi'}$ has at most one nonzero entry and its row sum is at most $\max_a\gamma_a<1$, so the series converges. Its terms are entrywise nonnegative matrices applied to $\bm g$, and its first term is $\bm g$. If $\bm g\ge0$, then $\vv_{\pi'}-\vv_\pi\ge\bm g\ge0$.
\end{proof}

\begin{proof}[Proof of Lemma~\ref{lem:gainid}]
With $\bm g$ as above, \eqref{eq:mono} holds for all policies $\pi,\pi'$. Since $\y^{\pi',q}=(I-P_{\pi'}^\top\Gamma_{\pi'})^{-1}\bm e_q$ is the transpose of the row of $(I-\Gamma_{\pi'}P_{\pi'})^{-1}$ that belongs to $q$,
\begin{align}
\vv_{\pi'}(q)-\vv_\pi(q)&=(\y^{\pi',q})^\top\bm g=\sum_sy^{\pi',q}_s\,r^\pi_{\pi'(s)}\nonumber\\
&=\sum_ax^{\pi',q}_a\,r^\pi_a.
\end{align}
Summing over $q$ gives the second identity.
\end{proof}

\begin{proof}[Proof of Lemma~\ref{lem:flow}]
(i) Let $a$ be a path action of $\pi$ with source $s$. Since $s$ lies on no cycle, the walk from any state under $\pi$ visits $s$ at most once. Hence $x^{\pi,q}_a$ is the product of the discounts along the walk from $q$ to $s$ if the walk reaches $s$, and zero otherwise, so $0\le x^{\pi,q}_a\le1$ and $x^{\pi,s}_a=1$. Summing over $q$ gives $1\le x^\pi_a\le n$, and since there are at most $n$ path actions, their total flux is at most $n^2$.

(ii) The walk from $q$ uses $\pi(q)$ at once and again after every turn around $C$, so $x^{\pi,q}_{\pi(q)}=\sum_{k\ge0}\gamma_C^k=1/(1-\gamma_C)$. Another action $b\in C$ is first used after a discount factor $\mu\in[\gamma_C,1]$, namely the product of the discounts along $C$ from $q$ to the source of $b$, and then once per turn, so $x^{\pi,q}_b=\mu/(1-\gamma_C)$. For the last claim, $\gamma_C\le\delta_C$ gives $1/(1-\gamma_C)\le1/(1-\delta_C)$, and Bernoulli's inequality gives $\gamma_C\ge\delta_C^{|C|}\ge1-|C|(1-\delta_C)\ge1-n(1-\delta_C)$.

(iii) Under a uniform discount, the walk from every state has total flux $\sum_{k\ge0}\gamma^k=1/(1-\gamma)$, so $\sum_ax^\pi_a=n/(1-\gamma)$. Let $C$ be a cycle of $\pi$ and $b\in C$. As $q$ ranges over the $|C|$ states of $C$, the number of steps from $q$ to the source of $b$ along $C$ takes every value in $\{0,\dots,|C|-1\}$ once, so these walks give $b$ the flux $(1+\gamma+\dots+\gamma^{|C|-1})/(1-\gamma^{|C|})=1/(1-\gamma)$. The other walks only add flux.
\end{proof}

\begin{lemma}[Bit lengths]\label{lem:bits}
Suppose that every reward and every discount is a quotient of two integers of absolute value less than $2^\ell$. Then for every policy, the values and gains are quotients of two integers with absolute values at most $2^{O(n\ell)}$, so their bit lengths are $O(n\ell)$.
\end{lemma}
\begin{proof}
Let $q$ lie on a cycle $C$ of a policy $\pi$, and let $a_0,\dots,a_{k-1}$ be the actions of $C$ in the order of the walk from $q$. Then
\begin{align}
\vv_\pi(q)=\frac{\sum_{j=0}^{k-1}\bigl(\prod_{i<j}\gamma_{a_i}\bigr)r_{a_j}}{1-\prod_{i<k}\gamma_{a_i}}.
\end{align}
Bringing the numerator and the denominator to the common denominator of the at most $2n$ input numbers involved writes $\vv_\pi(q)$ as a quotient of integers of absolute value at most $n2^{O(n\ell)}=2^{O(n\ell)}$. A state on a path has the value $r_a+\gamma_a\vv_\pi(\sigma(a))$ of its selected action $a$, and the walk from such a state reaches its cycle within $n$ steps, each of which multiplies the numerator and the denominator by integers of absolute value below $2^{O(\ell)}$. A gain is the difference of two such quotients, so its numerator and denominator are also bounded by $2^{O(n\ell)}$ in absolute value.
\end{proof}

\begin{lemma}[One state]\label{lem:onestate}
If $n=1$, then every run that switches only to actions of positive gain stops at an optimal policy after at most $m-1$ iterations.
\end{lemma}
\begin{proof}
Every action $a$ is a self-loop at the single state, and the policy that selects it has the value $r_a/(1-\gamma_a)$. If the current value is $v$, the gain of $a$ is $r_a+\gamma_av-v=(1-\gamma_a)\bigl(r_a/(1-\gamma_a)-v\bigr)$, which is positive only if $r_a/(1-\gamma_a)>v$. Every iteration therefore moves to an action with a strictly larger value, so the run visits at most $m$ distinct values, and it stops after at most $m-1$ iterations.
\end{proof}

The bound $m-1$ is attained. With three self-loops whose rewards are $0,2,1$ and whose discounts are $0,0,0.9$, the maximum-gain rule started at the first action moves to the second and then to the third.

\section{Proofs for the Anchored Certificate}\label{app:transfer}
Throughout this appendix $n\ge2$, and $\pi_0,\pi_1,\dots$ is an admissible run, where iteration $t$ maps $\pi_t$ to $\pi_{t+1}$. By Lemma~\ref{lem:step}, every iteration from a non-optimal policy increases $V$ by at least $\Delta(\pi_t)>0$. There are finitely many policies, so the run is finite and ends at an optimal policy, and every last policy that we use below exists. A path stage is a maximal sequence $\pi_a,\dots,\pi_b$ such that the iterations $a,\dots,b-1$ create no new cycle, and $\pi_b$ is its last policy.

\subsection{Path stages}\label{app:pathstage}
\begin{lemma}[Contraction within a path stage]\label{lem:32}
Let iteration $t$ create no new cycle, and let $\bar\pi$ be the last policy of the path stage that contains $\pi_t$ and $\pi_{t+1}$. Then
\begin{align}
V(\bar\pi)-V(\pi_{t+1})\le\Bigl(1-\frac1{n^2}\Bigr)\bigl(V(\bar\pi)-V(\pi_t)\bigr).
\end{align}
\end{lemma}
\begin{proof}
By Lemma~\ref{lem:gainid}, $V(\bar\pi)-V(\pi_t)=\sum_ar^{\pi_t}_ax^{\bar\pi}_a$. No iteration from $\pi_t$ to $\bar\pi$ creates a cycle, so every cycle of $\bar\pi$ is a cycle of $\pi_t$, and its actions have gain zero under $\pi_t$. The remaining terms belong to path actions of $\bar\pi$, whose total flux is at most $n^2$ by Lemma~\ref{lem:flow}(i), and all gains under $\pi_t$ are at most $\Delta(\pi_t)$. Hence $V(\bar\pi)-V(\pi_t)\le n^2\Delta(\pi_t)$. Lemma~\ref{lem:step} gives $V(\pi_{t+1})-V(\pi_t)\ge\Delta(\pi_t)\ge(V(\bar\pi)-V(\pi_t))/n^2$, and subtracting this from $V(\bar\pi)-V(\pi_t)$ proves the claim.
\end{proof}

\begin{lemma}[Path elimination]\label{lem:33}
Let $\pi$ be a policy of a path stage whose last policy $\bar\pi$ differs from $\pi$, and let $G=V(\bar\pi)-V(\pi)$. Then one of the following holds.
\begin{itemize}
\item[(a)] Some path action $a$ of $\pi$ satisfies $V(\bar\pi)-V(\rho)\ge G/n^2$ for every policy $\rho$ of the stage that selects $a$.
\item[(b)] Some cycle $C$ of $\pi$ satisfies $V(\bar\pi)-V(\rho)\ge G/n^2$ for every policy $\rho$ of the stage that contains $C$.
\end{itemize}
Consequently, after $1+\lceil\log_{n^2/(n^2-1)}n^2\rceil=O(n^2\log n)$ further iterations, the stage has ended, or no later policy of the stage selects $a$, or no later policy of the stage contains $C$.
\end{lemma}
\begin{proof}
By Lemma~\ref{lem:gainid} with base $\bar\pi$, $G=-\sum_ar^{\bar\pi}_ax^\pi_a$, and $G>0$ because $V$ increases in every iteration. Only actions selected by $\pi$ carry flux. We group the terms of this sum into one group for every path action of $\pi$ and one group for every cycle of $\pi$. There are at most $n$ groups and their contributions add up to $G$, so some group contributes at least $G/n$.

Suppose first that a path action $a$ with source $s$ has $-r^{\bar\pi}_ax^\pi_a\ge G/n$. Then $r^{\bar\pi}_a<0$, and $x^\pi_a\le n$ gives $-r^{\bar\pi}_a\ge G/n^2$. Let $\rho$ be a policy of the stage that selects $a$. By Lemma~\ref{lem:mono}, $\vv_\rho\le\vv_{\bar\pi}$, and $\vv_\rho(s)=r_a+\gamma_a\vv_\rho(\sigma(a))\le r_a+\gamma_a\vv_{\bar\pi}(\sigma(a))$. Hence case (a) holds, because
\begin{align}
V(\bar\pi)-V(\rho)&\ge\vv_{\bar\pi}(s)-\vv_\rho(s)\nonumber\\
&\ge\vv_{\bar\pi}(s)-r_a-\gamma_a\vv_{\bar\pi}(\sigma(a))\nonumber\\
&=-r^{\bar\pi}_a\ge G/n^2.
\end{align}

Suppose next that a cycle $C$ of $\pi$ has $\sum_{a\in C}(-r^{\bar\pi}_a)x^\pi_a\ge G/n$. The actions of $C$ alone determine the values of its states in every policy that contains $C$. We write $v_C(q)$ for these values, so that $v_C(q)=\vv_\pi(q)$ for $q\in C$, and let
\begin{align}
\Lambda_C=\sum_{q\in C}\bigl(\vv_{\bar\pi}(q)-v_C(q)\bigr),
\end{align}
which is a sum of nonnegative terms by Lemma~\ref{lem:mono}. For $q\in C$ and $a\in C$, let $\mu_{q,a}\in[\gamma_C,1]$ be the product of the discounts along $C$ from $q$ to the source of $a$. By Lemma~\ref{lem:flow}(ii), every policy that contains $C$ gives $a$ the flux $\mu_{q,a}/(1-\gamma_C)$ from $q$, so Lemma~\ref{lem:gainid} from $q$ with base $\bar\pi$ yields
\begin{align}\label{eq:cycid}
\sum_{a\in C}\bigl(-r^{\bar\pi}_a\bigr)\mu_{q,a}=(1-\gamma_C)\bigl(\vv_{\bar\pi}(q)-v_C(q)\bigr).
\end{align}
Now consider the flux of $\pi$ on $C$. A walk under $\pi$ that reaches $C$ first enters $C$ at some state $u\in C$, after a discount factor of at most one, and from then on it gives every $a\in C$ the flux $\mu_{u,a}/(1-\gamma_C)$ per unit of mass. Hence, for every $a\in C$,
\begin{align}
x^\pi_a=\frac1{1-\gamma_C}\sum_{u\in C}w_u\,\mu_{u,a},
\end{align}
where $w_u$ is the total discounted mass that enters $C$ first at $u$. Every $w_u$ is at least one, because the walk that starts at $u$ enters $C$ at $u$, and $\sum_{u\in C}w_u\le n$. Together with~\eqref{eq:cycid},
\begin{align}
\sum_{a\in C}\bigl(-r^{\bar\pi}_a\bigr)x^\pi_a=\sum_{u\in C}w_u\bigl(\vv_{\bar\pi}(u)-v_C(u)\bigr)\le n\Lambda_C.
\end{align}
The factor $1/(1-\gamma_C)$ has cancelled, and $\Lambda_C\ge G/n^2$. This proves case (b), because every policy $\rho$ of the stage that contains $C$ has $\vv_\rho=v_C$ on $C$ and $\vv_\rho\le\vv_{\bar\pi}$ elsewhere, hence $V(\bar\pi)-V(\rho)\ge\Lambda_C\ge G/n^2$.

For the consequence, Lemma~\ref{lem:32} shows that after $1+\lceil\log_{n^2/(n^2-1)}n^2\rceil$ further iterations of the stage, the current policy $\rho$ satisfies $V(\bar\pi)-V(\rho)\le(1-1/n^2)^{1+\lceil\log_{n^2/(n^2-1)}n^2\rceil}G<G/n^2$, and by monotonicity so does every later policy of the stage. This excludes $a$ from such policies in case (a) and $C$ in case (b).
\end{proof}

\begin{proof}[Proof of Lemma~\ref{lem:pathstage}]
Consider a path stage. Apply Lemma~\ref{lem:33} at its first policy, then at the policy reached $O(n^2\log n)$ iterations later, and so on. Every application that does not end the stage removes a path action from all later policies of the stage or breaks a cycle for the rest of the stage. A removed action is not selected again in the stage, so it is not chosen again in case (a). All cycles of policies in the stage are cycles of its first policy, so at most $n$ cycles can break. Hence the stage ends after at most $m+n+1$ applications. These take $O((m+n)n^2\log n)$ iterations, which is $O(n^2m\log n)$ because $n\le m$.
\end{proof}

\subsection{Cycle events under a uniform discount}\label{app:uniform}
\begin{proof}[Proof of Lemma~\ref{lem:count}]
For every policy $\rho$, Lemma~\ref{lem:gainid} with base $\popt$ gives $\gp(\rho)=-\sum_ar^{\popt}_ax^\rho_a$. Since $\popt$ is optimal, every gain $r^{\popt}_a$ is nonpositive, so this is a sum of nonnegative terms over the $n$ actions selected by $\rho$.

Fix a policy $\pi$ of the run with $\gp(\pi)>0$ and choose an action $a$ selected by $\pi$ with $-r^{\popt}_ax^\pi_a\ge\gp(\pi)/n$. If $a$ is a path action of $\pi$, then $x^\pi_a\le n$ gives $-r^{\popt}_a\ge\gp(\pi)/n^2$, and every policy $\rho$ that selects $a$ has $x^\rho_a\ge1$ and hence $\gp(\rho)\ge\gp(\pi)/n^2$. If $a$ is a cycle action of $\pi$, then $x^\pi_a\le n/(1-\gamma)$ gives $-r^{\popt}_a/(1-\gamma)\ge\gp(\pi)/n^2$, and every policy $\rho$ with $a$ on a cycle has $x^\rho_a\ge1/(1-\gamma)$ by Lemma~\ref{lem:flow}(iii) and hence $\gp(\rho)\ge\gp(\pi)/n^2$.

By (P2), the new cycle of every cycle event contains $a^\star$, so $M\ge\Delta(\pi)$, and Lemma~\ref{lem:massmain} shrinks $\gp$ by the factor $1-1/n$. Between cycle events, $\gp$ does not increase. After $1+\lceil\log_{n/(n-1)}n^2\rceil=O(n\log n)$ cycle events following $\pi$, the gap is below $\gp(\pi)/n^2$. From then on, no policy selects $a$ in the first case, and no policy has $a$ on a cycle in the second case. We call this an exclusion of $a$. An action excluded from cycles can afterwards be chosen only as a path action, and an action excluded from all policies is never chosen again, so every action is excluded at most twice. Repeating the argument from the current policy after each exclusion bounds the number of cycle events by $(2m+1)(1+\lceil\log_{n/(n-1)}n^2\rceil)=O(nm\log n)$.
\end{proof}

\subsection{Cycle events in a discount class}\label{app:class}
\begin{lemma}[Exclusion from a discount class]\label{lem:46}
Let $J=2+\lceil\log_{n^2/(n^2-1)}n^5\rceil$. Let the iterations $t_1<\dots<t_J$ of a run that satisfies (P2) be $\delta$-events anchored at the same state $s$, and let $C$ be the new $\delta$-cycle of iteration $t_1$, which passes through $s$. Then some action $a'\in C$ lies on no $\delta$-cycle of any policy $\pi_t$ with $t\ge t_J$.
\end{lemma}
\begin{proof}
Let $\pi=\pi_{t_1+1}$, $\hat\pi=\pi_{t_J}$ and $\pi'=\pi_{t_J+1}$, and let $\pi''$ be the last policy of the run in which $s$ lies on a $\delta$-cycle. The state $s$ lies on a $\delta$-cycle of $\pi'$, so $\pi''$ is $\pi'$ or a later policy, and the policies occur in the order~\eqref{eq:timeline}. For every $t$ up to the index of $\pi''$, let $D_t=\vv_{\pi''}(s)-\vv_{\pi_t}(s)$ be the distance of $s$ from its milestone. By Lemma~\ref{lem:mono}, $D_t$ is nonincreasing in $t$, and by Lemma~\ref{lem:milestone}, $D_{t_j+1}\le(1-1/n^2)\,D_{t_j}$ for $j=2,\dots,J-1$. Hence $D=D_{t_J}$ satisfies
\begin{align}
D&=\vv_{\pi''}(s)-\vv_{\hat\pi}(s)\le\Bigl(1-\frac1{n^2}\Bigr)^{J-2}D_{t_1+1}\nonumber\\
&\le n^{-5}\bigl(\vv_{\pi''}(s)-\vv_\pi(s)\bigr),
\end{align}
and therefore
\begin{align}\label{eq:ae}
\vv_\pi(s)-\vv_{\hat\pi}(s)=D-\bigl(\vv_{\pi''}(s)-\vv_\pi(s)\bigr)\le(1-n^5)D.
\end{align}
The last event $\hat\pi\to\pi'$ is admissible, satisfies (P2) and creates a $\delta$-cycle through $s$. The lower estimate in the proof of Lemma~\ref{lem:milestone} and monotonicity give
\begin{align}\label{eq:ae10}
\frac{\Delta(\hat\pi)}{n(1-\delta)}\le\vv_{\pi'}(s)-\vv_{\hat\pi}(s)\le\vv_{\pi''}(s)-\vv_{\hat\pi}(s)=D,
\end{align}
so in particular $D>0$.

Under $\pi$, the walk from $s$ stays on $C$, so Lemma~\ref{lem:gainid} from $s$ with base $\hat\pi$ gives $\vv_\pi(s)-\vv_{\hat\pi}(s)=\sum_{b\in C}r^{\hat\pi}_bx^{\pi,s}_b$. Choose $a'\in\argmin_{b\in C}r^{\hat\pi}_b$ and let $s'$ be its source. By~\eqref{eq:ae} the sum is negative, so $r^{\hat\pi}_{a'}<0$. Terms with nonnegative gain are nonnegative, a term with negative gain is at least its gain times $1/(1-\delta)$ because $x^{\pi,s}_b\le1/(1-\gamma_C)\le1/(1-\delta)$, and $C$ has at most $n$ actions. Hence $\vv_\pi(s)-\vv_{\hat\pi}(s)\ge n\,r^{\hat\pi}_{a'}/(1-\delta)$, and with~\eqref{eq:ae},
\begin{align}\label{eq:ae9}
\frac{r^{\hat\pi}_{a'}}{1-\delta}\le\Bigl(\frac1n-n^4\Bigr)D.
\end{align}

Suppose that a policy $\rho=\pi_t$ with $t\ge t_J$ has $a'$ on a $\delta$-cycle $C_\rho$, which then passes through $s'$. By Lemma~\ref{lem:gainid} from $s'$ with base $\hat\pi$, $\vv_\rho(s')-\vv_{\hat\pi}(s')=\sum_{b\in C_\rho}r^{\hat\pi}_bx^{\rho,s'}_b$. The term of $a'$ has flux $x^{\rho,s'}_{a'}=1/(1-\gamma_{C_\rho})\ge1/(n(1-\delta))$ and negative gain, so it is at most $r^{\hat\pi}_{a'}/(n(1-\delta))$. Each of the at most $n-1$ other terms is at most $\Delta(\hat\pi)/(1-\delta)\le nD$ by~\eqref{eq:ae10}. With~\eqref{eq:ae9},
\begin{align}
\vv_\rho(s')-\vv_{\hat\pi}(s')&\le\frac{r^{\hat\pi}_{a'}}{n(1-\delta)}+n^2D\nonumber\\
&\le\Bigl(\frac1{n^2}-n^3+n^2\Bigr)D<0
\end{align}
for $n\ge2$. Since $\rho$ is not earlier than $\hat\pi$, this contradicts Lemma~\ref{lem:mono}. Hence $a'$ lies on no $\delta$-cycle of any policy $\pi_t$ with $t\ge t_J$. Between these events, monotonicity suffices. The lower estimate in~\eqref{eq:ae10} uses (P2) at the last cycle event.
\end{proof}

\begin{proof}[Proof of Lemma~\ref{lem:count2}]
By (P2), every cycle event creates exactly one new cycle, which passes through the anchor state, so it is a $\delta$-event for exactly one value $\delta$, and $\delta$ ranges over the at most $m$ discounts of the actions. Fix $\delta$ and divide the $\delta$-events into consecutive groups of $n(J-1)+1$ events. In each complete group, some state $s$ anchors at least $J$ events. Lemma~\ref{lem:46}, applied to the first $J$ of them, gives an action $a'$ that lies on the $\delta$-cycle created by the first of these events and on no $\delta$-cycle from the last of them on. In particular, $a'$ differs from the actions obtained from earlier groups, which lie on no $\delta$-cycle during this group. Hence there are at most $m$ complete groups, and at most $(m+1)(n(J-1)+1)$ $\delta$-events. Since $\ln\bigl(n^2/(n^2-1)\bigr)\ge1/n^2$, we have $J=O(n^2\log n)$, and the number of $\delta$-events is $O(n^3m\log n)$.
\end{proof}

\begin{proof}[Proof of Theorem~\ref{thm:interface}(a)]
A run consists of path stages separated by cycle events, so with $K$ cycle events and stages of length at most $L$ it has at most $(K+1)L+K$ iterations. Lemma~\ref{lem:pathstage} gives $L=O(n^2m\log n)$. Under a uniform discount, $K=O(nm\log n)$ by Lemma~\ref{lem:count}, which gives $O(n^3m^2\log^2n)$ iterations. Under action-dependent discounts, $K=O(n^3m^2\log n)$ by Lemma~\ref{lem:count2}, which gives $O(n^5m^3\log^2n)$ iterations. No estimate depends on the discounts. The factor $1/(1-\gamma_C)$ cancels in Lemma~\ref{lem:33}, the factor $1/(1-\delta)$ cancels in Lemmas~\ref{lem:milestone} and~\ref{lem:46}, and the factor $1/(1-\gamma)$ in Lemma~\ref{lem:count} cancels against the total flux.
\end{proof}

\section{Proofs for the Aggregate Certificate}\label{app:massheavy}
The aggregate certificate allows several new cycles, none of which needs to contain $s^\star$. Its analysis therefore uses the gap of the total value, which requires a uniform discount.

\begin{lemma}[Counting gap contractions]\label{lem:shrinkcount}
Under a uniform discount, let $\theta\in(0,1]$ and let $E$ be a set of iterations of an admissible run such that $\gp(\pi_{t+1})\le(1-\theta/n)\,\gp(\pi_t)$ for every $t\in E$. Then $|E|=O((nm/\theta)\log n)$.
\end{lemma}
\begin{proof}
The gap does not increase along an admissible run. The proof of Lemma~\ref{lem:count} chooses, at any policy $\pi$ with $\gp(\pi)>0$, an action whose later use on a path or on a cycle requires a gap of at least $\gp(\pi)/n^2$. After $1+\lceil(2n/\theta)\ln n\rceil$ iterations of $E$ following $\pi$, the gap is at most $(1-\theta/n)^{1+(2n/\theta)\ln n}\gp(\pi)<e^{-2\ln n}\gp(\pi)=\gp(\pi)/n^2$, so this use is excluded. Since every action is excluded at most twice, we obtain $|E|\le(2m+1)\bigl(1+\lceil(2n/\theta)\ln n\rceil\bigr)=O((nm/\theta)\log n)$.
\end{proof}

\begin{proof}[Proof of Theorem~\ref{thm:interface}(b)]
By (P2$'$), every cycle event has $M\ge\theta\Delta(\pi)$, so Lemma~\ref{lem:massmain} shrinks $\gp$ by the factor $1-\theta/n$. Lemma~\ref{lem:shrinkcount}, applied to the set of cycle events, gives $K=O((nm/\theta)\log n)$. During path stages, (P1) and componentwise monotonicity give length $O(n^2m\log n)$ by Lemma~\ref{lem:pathstage}. Hence the run has $O(n^3m^2\log^2n/\theta)$ iterations for every value of the uniform discount.
\end{proof}

\section{Constructions and Omitted Proofs}\label{app:displaced}
The instances below are written with a base value. If every action $a$ of an instance has the reward $\lambda(1-\gamma_a)+\psi_a$ for a constant $\lambda$ and a bonus $\psi_a$, then every policy has the values $\vv_\pi=\lambda\bm 1+\bm d_\pi$, where $\bm d_\pi$ is the value vector of the same policy with the rewards $\psi_a$. In particular, the gain of an action $a\in A_s$ is
\begin{align}\label{eq:bonusgain}
r^\pi_a=\psi_a+\gamma_a\,d_\pi(\sigma(a))-d_\pi(s),
\end{align}
and we work with the increments $d_\pi$ and the bonuses $\psi_a$. A self-loop with bonus $\psi$ and discount $\gamma$ has the increment $\psi/(1-\gamma)$ when it is selected, and its gain at a state with increment $d$ is $(1-\gamma)\bigl(\psi/(1-\gamma)-d\bigr)$.

\subsection{Verification of Example~\ref{prop:need}}\label{app:need}
The policy $\pi$ selects the two reward-$0$ actions, so $\vv_\pi=(0,0)$. The gains of $a^\star$ and $b$ are $1$ and $1-\gamma\le1/3$, so $a^\star$ is the maximum-gain action and $\Delta(\pi)=1$. Switching both states is admissible and creates the single new cycle $\{b\}$, which avoids $s_0$. Its mass is the gain of $b$, so $M(\pi',\pi)=1-\gamma$, and (P2$'$) vetoes the switch of $s_1$ for every $\theta>1-\gamma$. The anchor $a^\star$ is a path action of $\pi'$ with $x^{\pi',s_0}_{a^\star}=1$.

The policy $\pS$ has the cycle $s_0\to s_1\to s_0$, so $\vv_{\pS}=\bigl(1/(1-\gamma^2),\gamma/(1-\gamma^2)\bigr)$ and $V(\pS)=1/(1-\gamma)$. The policy $\pi'$ has $\vv_{\pi'}(s_1)=(1-\gamma)/(1-\gamma)=1$ and $\vv_{\pi'}(s_0)=1+\gamma$, so $V(\pi')=2+\gamma$. Since $V(\pi)=0$, the two increases differ by the factor $(2+\gamma)(1-\gamma)\le3(1-\gamma)$.

At $\pS$, the selected actions have gain $0$, the self-loop at $s_0$ has gain $-1/(1+\gamma)$, and $b$ has gain $(1-\gamma)-\gamma/(1+\gamma)=(1-\gamma-\gamma^2)/(1+\gamma)$, which is negative because $\gamma\ge2/3$. Hence $\pS$ is optimal. At $\pi'$, the action of $s_1$ to $s_0$ has gain $\gamma\vv_{\pi'}(s_0)-\vv_{\pi'}(s_1)=\gamma^2+\gamma-1>0$, so $\pi'$ is not optimal.

\subsection{A worked example}\label{app:example}
Let $n=3$, give every state two actions, and use the uniform discount $1/2$. At $s_0$ the actions are a reward-$0$ self-loop and a reward-$1$ action to $s_2$. At $s_1$ they are a reward-$1$ action to $s_0$ and a reward-$1$ self-loop. At $s_2$ they are a reward-$(-1)$ action to $s_1$ and a reward-$1$ action to $s_0$. The initial policy selects the first action everywhere and has the values $(0,1,-1/2)$. The gains of the second actions are $3/4$ at $s_0$, $1/2$ at $s_1$ and $3/2$ at $s_2$, so the anchor is the action of $s_2$ to $s_0$. The candidate of $s_0$ closes the cycle $s_0\to s_2\to s_0$, which passes through the anchor state, and is accepted. The candidate of $s_1$ would close its self-loop, a second new cycle that avoids $s_2$, and is vetoed. The block switches $s_0$ and $s_2$ at once, and the resulting policy, with the values $(2,2,2)$, is optimal.

\subsection{Proof of Proposition~\ref{prop:sep}(i)}\label{app:star}
Every state $s_i$ with $i<n$ has a reward-$0$ self-loop with a discount $\alpha_i$ and a reward-$1$ action to $s_n$ with a discount $\beta_i$, and $s_n$ has a single action, a reward-$1$ self-loop with a discount $\gamma_n$. All discounts are arbitrary in $[0,1)$. The initial policy selects all self-loops, so $\vv(s_n)=1/(1-\gamma_n)>0$ and $\vv(s_i)=0$, and the action of $s_i$ to $s_n$ has the positive gain $1+\beta_i\vv(s_n)$. No switch creates a new cycle, because the self-loop at $s_n$ is already selected, so the anchored rule accepts all $n-1$ switches. In the resulting policy every $s_i$ has the value $1+\beta_i\vv(s_n)>0$, and its self-loop has the gain $-(1-\alpha_i)\vv(s_i)<0$, so this policy is optimal. Single-switch PI changes one state per iteration. While $s_i$ selects its self-loop, its value is $0$ and its other action has positive gain, and once it has switched, its self-loop has negative gain. Hence every $s_i$ switches exactly once, and these $n-1$ switches take $n-1$ iterations of single-switch PI.

\subsection{Proof of Proposition~\ref{prop:sep}(ii): a ring with traps}\label{app:ring}
Let $n=2k$ with $k\ge2$ and use the uniform discount $\gamma=1-1/n$, so that $1/(1-\gamma)=n$. The states are $u_0,\dots,u_{k-1}$ and $z_0,\dots,z_{k-1}$, with indices modulo $k$, and every action has the reward $1+\psi$ for a bonus $\psi$, which has the form above with the base value $\lambda=n$.
\begin{itemize}
\item The state $u_i$ has a self-loop with bonus $0$ and an action to $z_i$ with bonus $\xi_i$, where $\xi_0=1$ and $\xi_i=1/8$ for $i\ne0$.
\item The state $z_i$ has an action to $u_{i+1}$ with bonus $0$ and a self-loop with bonus $1/16$, the trap at $z_i$.
\end{itemize}
The initial policy selects the bonus-$0$ actions, so every increment is $0$. All rewards lie in $[1,2]$, every state has two actions with distinct successors, and the available actions contain the cycle $u_0\to z_0\to u_1\to\dots\to z_{k-1}\to u_0$, so the transition graph is strongly connected. A selected trap has the increment $\omega=n/16$. We use $(1-1/n)^n\ge1/4$ for $n\ge2$, which holds because $x\ln(1-1/x)$ is increasing for $x>1$ and equals $\ln(1/4)$ at $x=2$.

\textbf{The ring is optimal.} Let $R$ select the action of every $u_i$ to $z_i$ and the action of every $z_i$ to $u_{i+1}$. Then $d_R(u_i)=\xi_i+\gamma^2d_R(u_{i+1})$ and $d_R(z_i)=\gamma\,d_R(u_{i+1})$. If $j_i\in\{0,\dots,k-1\}$ is the number of two-edge advances from $u_{i}$ to $u_0$ along the ring, summing around the ring gives
\begin{align}
d_R(u_i)=\frac{1/8}{1-\gamma^2}+\frac{(7/8)\gamma^{2j_i}}{1-\gamma^{n}}.
\end{align}
Hence $d_R(z_i)-\omega=\gamma d_R(u_{i+1})-\frac{1}{16(1-\gamma)}=-\frac{1}{16(1+\gamma)}+\frac{(7/8)\gamma^{2j_{i+1}+1}}{1-\gamma^n}\ge-\frac1{16}+\frac78\cdot\frac14=\frac5{32}$, because $\gamma^{2j_{i+1}+1}\ge\gamma^n\ge1/4$. By~\eqref{eq:bonusgain} the trap at $z_i$ has the gain $(\omega-d_R(z_i))/n<0$ and the self-loop at $u_i$ has the gain $-d_R(u_i)/n<0$. All other gains are zero, so $R$ is optimal.

\textbf{Anchored rule.} The unique maximum-gain action is the action of $u_0$, with gain $1$. The other candidates are the actions of $u_1,\dots,u_{k-1}$ with gain $1/8$, processed before the traps with gain $1/16$. Switching a set of states $u_i$ that contains $u_0$ creates no new cycle unless the set contains all of them, and then it creates exactly the ring through $u_0$, so all these candidates are accepted. Every trap would then break the ring and create a new self-loop at $z_i$, which avoids $u_0$, so all $k$ traps are vetoed. The first iteration therefore switches $k$ states at once and reaches the optimal policy $R$.

\textbf{Single-switch PI.} All increments stay nonnegative by Lemma~\ref{lem:mono}. While $u_i$ selects its self-loop, $d(u_i)=0$ and its action to $z_i$ has gain $\xi_i+\gamma d(z_i)\ge1/8$. A trap at a state with increment $d\ge0$ has gain $1/16-d/n\le1/16$. After $u_i$ has switched, $d(u_i)>0$ and its self-loop has negative gain. Hence every iteration switches a state $u_i$ that has not switched before, and after $k$ iterations the policy is $R$.

\textbf{Howard's rule.} In the first iteration every state is improvable, so Howard's rule switches every $u_i$ to $z_i$ and every $z_i$ to its trap. Then $d(z_i)=\omega$, $d(u_i)=\xi_i+\gamma\omega$, and by~\eqref{eq:bonusgain} the action of $z_i$ back to $u_{i+1}$ has the gain $\gamma\xi_{i+1}+\gamma^2\omega-\omega=\gamma\xi_{i+1}-(1+\gamma)/16$. This equals $g_1:=\gamma-(1+\gamma)/16>0$ for $i=k-1$ and $\gamma/8-(1+\gamma)/16=-1/(16n)<0$ otherwise. The self-loops of the states $u_i$ have negative gains. Hence the second iteration repairs only the trap at $z_{k-1}$.

We show by induction that the iterations $2,\dots,k+1$ repair the traps at $z_{k-1},z_{k-2},\dots,z_0$ in this order. Before iteration $j+1$ with $1\le j\le k$, the traps at $z_{k-1},\dots,z_{k-j+1}$ are repaired, and the frontier is $z_i$ with $i=k-j$. As long as $z_0$ still selects its trap, the ring is not closed, so repairing a trap does not change the values downstream of it, and a repaired $z$ gains exactly its repair gain. Let $g_j$ be the gain of the repair at the frontier. For $j\ge2$, the state $z_{i+1}$ was repaired in the previous iteration with gain $g_{j-1}$, so $d(z_{i+1})=\omega+g_{j-1}$ and $d(u_{i+1})=1/8+\gamma(\omega+g_{j-1})$, which gives
\begin{align}
g_j=\gamma\,d(u_{i+1})-\omega=\gamma^2g_{j-1}-\frac1{16n}.
\end{align}
Since $\gamma\ge3/4$, we have $g_1=(15\gamma-1)/16\ge13/32$, and for $1\le j\le k$,
\begin{align}
g_j&=\gamma^{2(j-1)}g_1-\frac1{16n}\sum_{i'=0}^{j-2}\gamma^{2i'}\nonumber\\
&\ge\frac14\cdot\frac{13}{32}-\frac{k-1}{16n}\ge\frac{13}{128}-\frac1{32}=\frac9{128}>0.
\end{align}
Every other unrepaired trap $z_{i'}$ with $i'<i$ still has the gain $-1/(16n)$, because $z_{i'+1}$ still selects its trap. A repaired $z$ has an increment above $\omega$, so its trap has negative gain, and every $u$ has a positive increment, so its self-loop has negative gain. Hence every iteration from the second to the $(k+1)$st repairs exactly one trap. After the last repair the policy is $R$, so Howard's rule needs $k+1$ iterations. The initial ties do not affect the full Howard update, and each subsequent update has only one improving switch.

\subsection{Proof of Proposition~\ref{prop:sep}(iii): a chain with feeders}\label{app:chain}
Let $n=2k$ with $k\ge3$. The states are the core states $c_0,\dots,c_{k-1}$ and the feeder states $f_1,\dots,f_k$. Every action $a$ has the reward $2(1-\gamma_a)+\psi_a$ with a bonus $\psi_a$, except the bridges below, and all discounts lie in $[1/3,2/3]$. Fix a core bonus $\zeta\in[1,9/8]$ and, for $1\le i\le k-1$,
\begin{align}
\nu_i=\frac18\Bigl(1+\frac{i-1}{2k}\Bigr),\qquad\tau_i=\nu_i\prod_{j=2}^{i}\alpha_j,
\end{align}
where the empty product is one.
\begin{itemize}
\item The state $c_0$ has a self-loop with discount $\alpha_0$ and bonus $0$, an action to $c_1$ with discount $\beta_0$ and bonus $\zeta$, and bridges with reward $1/4$ to $c_{k-1}$ and to every feeder, whose discounts lie in $[1/3,1/2]$.
\item For $1\le i\le k-1$, the state $c_i$ has an action to $c_{i-1}$ with discount $\alpha_i$ and bonus $0$, and a self-loop, the trap at $c_i$, with discount $\beta_i$ and bonus $(1-\beta_i)\tau_i$, so that the trap has the increment $\tau_i$.
\item The feeder $f_j$ has a self-loop with bonus $0$ and an action to some core state with bonus $\phi_j\in[1/8,1/4]$.
\end{itemize}
The initial policy selects the bonus-$0$ actions, so every value is $2$ and every increment is $0$. The bridges make the transition graph strongly connected, and the instance has $m=5k+1$ actions, $k+3$ of them at $c_0$.

\textbf{Initial gains and bridges.} At the initial policy, the action of $c_0$ to $c_1$ has gain $\zeta\ge1$, the trap at $c_i$ has gain $(1-\beta_i)\tau_i\le\frac23\nu_i<\frac18$, and the action of $f_j$ has gain $\phi_j\in[1/8,1/4]$. A bridge $a$ has $\gamma_a\le1/2$, so its reward $1/4$ equals $2(1-\gamma_a)+\psi_a$ with a negative bonus $\psi_a$. Along any walk, the terms $2(1-\gamma_a)$ weighted by the discount products sum to $2$, every bonus is at most $9/8$ and the discount products sum to at most $\sum_{t\ge0}(2/3)^t=3$. Hence every value of every policy is at most $2+\frac{27}{8}=\frac{43}{8}$, and the action value of a bridge is at most $\frac14+\frac12\cdot\frac{43}{8}<3$. At the initial policy the action value of a bridge is at most $\frac14+\frac12\cdot2<2$. In all three rules below, $c_0$ switches to $c_1$ in the first iteration and never switches back, and from then on its increment is at least $\zeta\ge1$, so its value is at least $3$. Hence no bridge ever has positive gain.

\textbf{The target policy is optimal.} Let $T$ select the action of $c_0$ to $c_1$, the action of every $c_i$ to $c_{i-1}$ and the action of every feeder into the core. Then $d_T(c_0)=\zeta+\beta_0d_T(c_1)$ and $d_T(c_1)=\alpha_1d_T(c_0)$, so
\begin{align}
d_T(c_0)&=\frac{\zeta}{1-\beta_0\alpha_1},\qquad d_T(c_i)=d_T(c_1)\prod_{j=2}^{i}\alpha_j,\nonumber\\
d_T(c_1)&=\frac{\alpha_1\zeta}{1-\beta_0\alpha_1}\ge\frac{1/3}{1-1/9}=\frac38.
\end{align}
Since $\nu_i<3/16<d_T(c_1)$, we have $\tau_i<d_T(c_i)$, and the trap at $c_i$ has the gain $(1-\beta_i)(\tau_i-d_T(c_i))<0$. The self-loop at $c_0$ and the self-loops of the feeders have negative gains because their states have positive increments, and the bridges have negative gains. Hence $T$ is optimal.

\textbf{Anchored rule.} The anchor is the action of $c_0$ to $c_1$, whose switch closes the cycle $c_0\to c_1\to c_0$ through $c_0$. The feeders come next in the order of gains. Their switches create no new cycle and are accepted. The trap at $c_i$ would create a new self-loop that avoids $c_0$ and is vetoed. In its first iteration the anchored rule therefore switches $k+1$ states at once and vetoes $k-1$ traps, which leads to $T$.

\textbf{Single-switch PI.} The first iteration switches $c_0$. Afterwards the core states have their increments under $T$, so every trap has negative gain, and the only improvable states are the feeders. A feeder's switch changes no other value, because only bridges lead to feeders. Hence the feeders switch one at a time in the next $k$ iterations, so that single-switch PI needs $k+1$ iterations in total.

\textbf{Howard's rule.} The first iteration switches $c_0$ to $c_1$, every core state $c_i$ with $i\ge1$ to its trap and every feeder into the core. Then $d(c_i)=\tau_i$ for $i\ge1$ and $d(c_0)=\zeta+\beta_0\tau_1$. The action of $c_1$ back to $c_0$ has the gain $\alpha_1(\zeta+\beta_0\tau_1)-\tau_1\ge\frac13-\frac18>0$. For $i\ge2$, the action of $c_i$ back to $c_{i-1}$ has the gain
\begin{align}
\alpha_i\tau_{i-1}-\tau_i=\bigl(\nu_{i-1}-\nu_i\bigr)\prod_{j=2}^{i}\alpha_j<0.
\end{align}
The other actions have nonpositive gains, so the second iteration repairs exactly the trap at $c_1$. Now let $2\le j\le k-1$ and suppose that the iterations $2,\dots,j$ have repaired the traps at $c_1,\dots,c_{j-1}$. Then $c_0,\dots,c_{j-1}$ have their increments under $T$, and the return of $c_j$ has the gain $\alpha_jd_T(c_{j-1})-\tau_j=\bigl(d_T(c_1)-\nu_j\bigr)\prod_{l=2}^{j}\alpha_l>0$. The returns of $c_i$ with $i>j$ still have the negative gains above, the repaired traps have negative gains, and no other action has positive gain. Hence iteration $j+1$ repairs exactly the trap at $c_j$. After $k-1$ repairs the policy is $T$, so Howard's rule needs $k$ iterations.

\subsection{A lower bound of order n}\label{app:lower}
\begin{proposition}[A uniform-discount lower bound]\label{prop:lb}
For every $n\ge2$ and every $\gamma\in(0,1)$ there is a deterministic MDP with $n$ states and uniform discount $\gamma$ on which the anchored rule, gated Howard PI, single-switch PI and Howard's rule all need exactly $n-1$ iterations from a fixed initial policy.
\end{proposition}
\begin{proof}
The state $n$ has a reward-$1$ self-loop, and every state $i<n$ has a reward-$0$ self-loop and a reward-$0$ action to $i+1$. Starting from all self-loops, $\vv(n)=1/(1-\gamma)$ and $\vv(i)=0$ for $i<n$. Only the state $n-1$ has an action of positive gain, and after it switches, only $n-2$ does, and so on. Hence every iteration switches exactly one state and creates no new cycle, so all four rules perform the same $n-1$ iterations.
\end{proof}

\section{Experimental Instances and Additional Results}\label{app:experiments}
\textbf{Software and hardware.} Every value, gain and cycle test uses exact rational arithmetic with the \texttt{fractions} module of Python~3.9.6. The original experiment summaries used NumPy~2.0.2 and Matplotlib~3.9.4. Figure~\ref{fig:exp} was redrawn from the archived arrays. The original runs used an Apple M4 with $10$ cores and $24$~GB of memory under macOS, without a GPU. An iteration is one accepted update, and a run stops at the first policy with no positive gain. All rules break ties by the indices of the states and of the actions.

\textbf{ACR family.} For an integer $h\ge2$ the instance has the states $p_1,\dots,p_h$ and $p'_1,\dots,p'_h$, so $N=2h$, and a uniform discount $\gamma$. Its actions are
\begin{itemize}
\item $p'_i\to p'_j$ for $j<i$, with reward $(h+1)^2$,
\item $p'_i\to p_j$ for $1\le j\le h$, with reward $0$,
\item $p_i\to p'_j$ for $j\le i$, with reward $(h+1)^2$,
\item $p_i\to p_j$ for $j<i$, with reward $0$,
\item the self-loop at $p_i$, with reward $h(h+1)+i$.
\end{itemize} The initial policy sends every state to $p_1$, and at $p_1$ this is its self-loop. This is the discounted version of the family of \citet{asadi2025lower} used in all ACR experiments. The discount sweep fixes $N=20$ and uses $1-\gamma\in\{10^{-1},5\cdot10^{-2},2\cdot10^{-2},10^{-2},5\cdot10^{-3},10^{-3},10^{-4},10^{-5},10^{-6}\}$. The size sweep fixes $\gamma=0.999$ and uses $N=4,6,\dots,32$, and separate runs of the anchored rule and Howard's rule extend the sweep to $N=50$.

\textbf{Additional observations on the ACR family.} At $N=20$ the anchored count drops to $13$ at $1-\gamma=2\cdot10^{-2}$. There the gain of an additional switch of $p'_1$ to $p_{10}$ becomes positive before $p_{10}$ adopts its self-loop, so both switches enter one block. This gain changes sign at $\gamma\approx0.98146$, and exact comparisons rule out rounding effects. A discount-independent bound limits only the worst case, so the count need not be monotone in $\gamma$. At $N=24$ all $75$ vetoes of the anchored rule reject a state adopting its own cheap self-loop, and the run creates one cycle in total, whereas Howard's rule adopts $h$ self-loops and abandons $h-1$ of them.

\textbf{Random instances with action-dependent discounts.} For every size $n\in\{8,12,16,24,32\}$ we draw $50$ instances. Every state has three actions whose successors are drawn without replacement from $[n]$, so the transition graph has no parallel actions. Rewards are integers drawn uniformly from $\{-9,\dots,9\}$, and the discounts are $\gamma_a=1-\kappa_a\varepsilon$ with integers $\kappa_a$ drawn uniformly from $\{1,\dots,9\}$, for $\varepsilon\in\{10^{-1},10^{-2},10^{-3},10^{-6},10^{-9}\}$. Rewards, successors, the integers $\kappa_a$, the initial policy, which selects the first action at every state, and the unfreezing orders are the same for all $\varepsilon$, so the sweep is paired. The uniform-discount control replaces every $\gamma_a$ by $1-\varepsilon$ on the same instance. Freezing PI follows the schedule of \citet{madani2002policy} with Howard updates on the unfrozen states and counts these updates. We report its median over three unfreezing orders, by index, by reverse index and in a random order. Under action-dependent discounts, the bound of \citet{madani2002policy} for freezing PI depends on the input magnitudes. At every anchored iteration the code checks that at most one new cycle appears and that it passes through the anchor state, and at termination it checks that no gain is positive. All $1250$ runs passed these checks.

\textbf{Random instances with a uniform discount.} The block-size sweep uses $n=6,10,\dots,46$, the discount $0.9$ and $24$ instances per size. Every state draws three actions with rewards uniform in $\{-9,\dots,9\}$, and actions with the same source and successor are merged by keeping the largest reward, which is valid under a uniform discount. The confidence bands are normal-approximation $95\%$ intervals.

\textbf{Constructed families.} The ring instance of Table~\ref{tab:runtime} is family (ii) of Proposition~\ref{prop:sep} with $n=32$ and $\gamma=31/32$. Exact runs for $n\in\{4,8,16,32,64\}$ give $1$, $n/2$ and $n/2+1$ iterations for the anchored rule, single-switch PI and Howard's rule, as the proposition states. The chain instances are family (iii) with $k\in\{3,5,8,12\}$ and four instances per value of $k$, both with all discounts equal to $1/2$ and with discounts drawn from $[1/3,2/3]$. The bonuses, the discounts, the targets of the feeders and the state labels are drawn at random within the ranges of Appendix~\ref{app:chain}. All $32$ instances give $1$, $k+1$ and $k$ iterations. Table~\ref{tab:runtime} uses the four instances with $k=12$ and drawn discounts.

\textbf{Multi-ring family.} An instance consists of $q$ rings of four states. In every ring, the first three states start on a self-loop and can switch to the next state of the ring, and the last state starts on the action back to the first state and can switch to a self-loop, its trap. Every action has the reward $2(1-\gamma_a)$ plus a bonus, which is $0$ for the initial actions, drawn from $[1,9/8]$ for the first forward action, from $[1/4,3/8]$ for the other forward actions and from $[1/32,1/16]$ for the traps. In addition, the last state of every ring has a bridge with reward $-10$ to the first state of the next ring, so the transition graph is strongly connected, and no bridge is ever selected. Discounts lie in $[1/3,2/3]$, and state labels are permuted at random. The optimal policy closes every ring. We follow the runs through the increments, the values minus the common initial value $2$, which start at zero and never decrease. In the first anchored step every forward gain is at least $1/4$ and every trap gain is at most $1/16$. The gate accepts all forward switches in the ring of the anchor. In every other ring it vetoes only the last forward switch, which would close a cycle away from the anchor, and it vetoes every trap for the same reason. Each remaining gap is then a state on its original self-loop with increment zero, and its forward gain is still at least $1/4$ because its successor has a nonnegative increment. A state that has already switched forward has a positive increment, so its self-loop, whose bonus is zero, has negative gain. Hence each later anchor fills one gap and closes that ring, and all other closures and all traps are vetoed, so the anchored rule takes exactly $q$ steps, one per ring.

Single-switch PI also makes all $3q$ forward switches before any trap. Once a ring is complete, the increment of its last state is at least $1/3$, because this state leads to a state whose forward bonus is at least $1$, whereas its trap would give an increment of at most $(1/16)/(1-2/3)=3/16$. Howard's rule first switches every forward state and every trap, and by the same comparison every last state leaves its trap in the second update, which completes all rings. Table~\ref{tab:runtime} uses $q=8$, with eight instances under a uniform discount and eight under action-dependent discounts.

\textbf{Threshold sweep for gated Howard PI.} Table~\ref{tab:theta} reports the number of iterations of $\mathrm{GH}_\theta$ on the ACR family with $\gamma=0.999$. The value $\theta=0$ lies outside Theorem~\ref{thm:gh} and reproduces Howard's rule exactly. The count is not monotone in $\theta$, as the row $N=10$ shows.

\begin{table}[t]
\centering
{\small
\begin{tabular}{@{}lrrrrrrr@{}}
\toprule
$N$ & $\theta=0$ & $1/N$ & $1/10$ & $1/4$ & $1/2$ & $3/4$ & $1$\\
\midrule
$10$ & 26 & 26 & 26 & 22 & 16 & 17 & 17\\
$12$ & 35 & 35 & 35 & 31 & 25 & 19 & 19\\
$16$ & 56 & 56 & 56 & 46 & 31 & 32 & 24\\
$20$ & 81 & 81 & 81 & 63 & 47 & 38 & 38\\
$24$ & 110 & 110 & 106 & 82 & 64 & 55 & 45\\
$32$ & 180 & 180 & 162 & 116 & 95 & 85 & 71\\
\bottomrule
\end{tabular}}
\caption{Iterations of $\mathrm{GH}_\theta$ on the ACR family with $\gamma=0.999$. The column $\theta=0$ is Howard's rule.}
\label{tab:theta}
\end{table}

\section{Running-Time Measurements}\label{app:timing}
\textbf{Instances.} The timing suite was fixed before any measurement and consists of $72$ instances: the ACR instance with $N=32$ and $\gamma=0.999$, the $50$ random instances with $n=32$ and $\varepsilon=10^{-9}$, the four chain instances with $n=24$ and the $16$ multi-ring instances with $n=32$ described in Appendix~\ref{app:experiments}, and the ring instance with $n=32$.

\textbf{Evaluator and drivers.} All three rules use the same exact evaluator. It computes, for every cycle of the policy graph, the discounted reward and the discount product, and then substitutes back along the trees, with $O(n)$ arithmetic operations on rationals. Before timing, its values were compared with a dense exact solver on all $768$ policy graphs with at most three states and discounts in $\{0,1/2,2/3\}$, and every policy, value, gain and accepted set along all $216$ runs of the suite was compared with the reference implementation. Single-switch PI selects the maximum gain with the same tie-breaking, Howard's rule switches all improvable states without sorting, and the anchored rule sorts its candidates and calls the original gate without modification.

\textbf{Protocol.} Every rule ran once without timing and then nine times with timing on every instance, so the suite has $1944$ timed runs. The order of the rules rotates, and each rule occupies each position three times. Garbage collection is run before each instance and disabled during the runs. The total time of a run starts at the initialization of the driver and includes the final stopping test. It covers evaluation, gains, selection or sorting, gate construction and policy updates. Instance generation and separate validation checks are excluded. The gate time covers the complete construction of the anchored block, including the candidate policy graphs, all cycle tests and the decisions, and the sorting time is measured separately. We take the median of the nine runs of an instance and then the median over the instances of a family. Shares are computed for every run before the same two medians are taken, so they are not ratios of medians. The measurements ran on an Apple M4 under macOS~15.8 with Python~3.9.6, without pinning processes to cores and without stopping other processes on the machine.

\textbf{Results.} Table~\ref{tab:phases} breaks the running time down by phase. Gain computation is the largest timed phase for the anchored rule on the ACR, random and multi-ring instances. Gate construction is the largest phase on the ring and chain instances. The anchored rule was faster than single-switch PI on all $72$ instances. Against Howard's rule it was faster on the ACR instance, the ring instance and all four chain instances, faster on $1$ and slower on $49$ of the random instances, and slower on all $16$ multi-ring instances. On the random instances the anchored rule needs fewer iterations than Howard's rule on $3$ instances, the same number on $10$ and more on $37$. The shares describe complete runs of the anchored rule and are not the extra cost relative to Howard's rule.

\begin{table*}[t]
\centering
{\small
\setlength{\tabcolsep}{5pt}
\begin{tabular}{@{}llrrrrrrr@{}}
\toprule
Family & Rule & iterations & total & evaluation & gains & selection & gate & gate share\\
\midrule
ACR & anchored & 33 & 73.94 & 2.26 & 64.61 & 0.68 & 6.36 & 8.6\%\\
 & single-switch & 48 & 89.60 & 3.08 & 86.01 & 0.49 & & \\
 & Howard & 180 & 343.68 & 11.62 & 331.82 & 0.10 & & \\
\midrule
random & anchored & 8 & 6.83 & 1.08 & 4.31 & 0.20 & 1.10 & 16.7\%\\
 & single-switch & 29.5 & 16.64 & 3.13 & 13.15 & 0.23 & & \\
 & Howard & 6 & 3.40 & 0.64 & 2.75 & 0.00 & & \\
\midrule
ring & anchored & 1 & 1.25 & 0.27 & 0.41 & 0.05 & 0.53 & 41.6\%\\
 & single-switch & 16 & 4.81 & 1.45 & 3.13 & 0.22 & & \\
 & Howard & 17 & 4.88 & 1.58 & 3.32 & 0.00 & & \\
\midrule
chain & anchored & 1 & 0.84 & 0.13 & 0.32 & 0.05 & 0.34 & 41.2\%\\
 & single-switch & 13 & 3.22 & 0.92 & 2.23 & 0.06 & & \\
 & Howard & 12 & 2.95 & 0.85 & 2.10 & 0.00 & & \\
\midrule
multi-ring & anchored & 8 & 3.98 & 1.00 & 1.76 & 0.11 & 1.12 & 28.2\%\\
 & single-switch & 24 & 7.73 & 2.78 & 4.76 & 0.19 & & \\
 & Howard & 2 & 0.90 & 0.33 & 0.57 & 0.00 & & \\
\bottomrule
\end{tabular}}
\caption{Running time in milliseconds by phase, as medians over nine runs per instance and then over the instances of a family. Selection is the sorting of the candidates for the anchored rule and the choice of the switched states for the other rules. The phases are separate medians, so their sum can differ from the median total time of a run.}
\label{tab:phases}
\end{table*}

\section{Instances with Few Cycles}\label{app:extra}
This appendix, which is independent of the gated rules, gives a structural condition on the transition graph under which every admissible run has a discount-independent, strongly polynomial iteration bound. A total-work bound also requires a bound on the work per update, such as $O(m+n)$ for Howard's rule. We assume $n\ge2$ here, since Appendix~A covers the case $n=1$.

\begin{lemma}[No rebirth]\label{xlem:norebirth}
Let $\pi_0,\pi_1,\dots$ be a run of a rule that switches only to actions of positive gain. If a cycle $C$ belongs to $\pi_t$ but not to $\pi_{t+1}$, then $C$ belongs to no policy $\pi_{t'}$ with $t'>t$.
\end{lemma}
\begin{proof}
Every policy that contains $C$ gives the states of $C$ the values $v_C(q)$, which depend only on the actions of $C$. Iteration $t$ breaks $C$, so some $q\in C$ switches to an action $a$ with $r^{\pi_t}_a>0$, and~\eqref{eq:mono} gives $\vv_{\pi_{t+1}}(q)\ge\vv_{\pi_t}(q)+r^{\pi_t}_a>v_C(q)$. Values never decrease along the run by Lemma~\ref{lem:mono}, so no later policy has the value $v_C(q)$ at $q$ or contains $C$.
\end{proof}

\begin{proposition}[Few cycles]\label{xprop:fewcycles}
Let $N_{\mathrm{cyc}}$ be the number of simple cycles of the transition graph, each identified by its set of actions. Every admissible run has at most $N_{\mathrm{cyc}}$ cycle events and reaches an optimal policy within $O\bigl((N_{\mathrm{cyc}}+1)n^2m\log n\bigr)$ iterations.
\end{proposition}
\begin{proof}
A cycle created by an iteration is not a cycle of the previous policy. If it had been a cycle of an earlier policy, it would have been broken in between, which Lemma~\ref{xlem:norebirth} excludes. Hence every cycle event creates a cycle that never appeared before, there are at most $N_{\mathrm{cyc}}$ cycle events, and Lemma~\ref{lem:pathstage} bounds the path stages between them.
\end{proof}

Let $Q_1,\dots,Q_p$ be the strongly connected components of the transition graph. Let $n_i$ be the number of states of $Q_i$, let $m_i$ be the number of actions whose source and successor lie in $Q_i$, and put $\chi_i=m_i-n_i+1$ and $\chi^\star=\max_i\chi_i$.

\begin{corollary}[Bounded cycle rank of the components]\label{xcor:rank}
We have $N_{\mathrm{cyc}}\le\sum_i(2^{\chi_i}-1)\le n(2^{\chi^\star}-1)$. Hence every admissible run reaches an optimal policy within $O(2^{\chi^\star}n^3m\log n)$ iterations, which is strongly polynomial whenever $\chi^\star=O(\log(n+m))$.
\end{corollary}
\begin{proof}
Every simple cycle lies inside one component. Fix $i$ and consider the undirected multigraph on the states of $Q_i$ with one edge for every action inside $Q_i$. It is connected, and its cycle space over the two-element field has dimension $\chi_i$. The actions of a simple directed cycle form a nonempty set of edges in which every state has even degree, so they form a nonzero element of the cycle space, and distinct cycles give distinct elements. Hence $Q_i$ has at most $2^{\chi_i}-1$ simple cycles, and $p\le n$. Proposition~\ref{xprop:fewcycles} then completes the proof.
\end{proof}

The cycle rank must be taken per component. The cycle rank of the whole graph adds nothing, because an instance with total cycle rank $\chi$ has at most $\prod_s|A_s|\le2^{\chi-1}$ policies, and a rule that increases $V$ in every iteration visits each policy at most once. In contrast, the instances of Proposition~\ref{prop:lb} have $\chi^\star=1$, since every component is a single state with one self-loop, and they have $2^{n-1}$ policies.

\section{Turn-Based Games}\label{app:games}
Against a fixed strategy of the opponent, a two-player turn-based deterministic game is a deterministic MDP for the maximizer. All results above apply to it, because the block of the maximizer is an admissible step and (P2) and (P2$'$) are tested on a single policy graph.

Strategy iteration with best responses does not inherit them. The evaluated policy graph is determined by both players. When the maximizer switches, the best response of the minimizer can change at states that the maximizer does not control and can close a cycle that contains none of the switched states of the maximizer, the anchor included. In Example~\ref{prop:need}, assign $s_1$ to the minimizer. While $s_0$ takes its zero self-loop, returning to $s_0$ gives $s_1$ value zero, below the self-loop value one. After $s_0$ takes the anchor, returning gives $\gamma/(1-\gamma^2)>1$ for $\gamma\ge2/3$, so the minimizer chooses the self-loop. The minimizer thus plays the role of the uncertified extra switch in Example~\ref{prop:need}, and the anchor keeps the flux one instead of the cycle flux $1/(1-\gamma_C)$. Under a uniform discount, the milestone estimate can then deteriorate by a factor of order $1/(1-\gamma)$. In the one-player setting the rule vetoes such a candidate, while in the game the switch belongs to the opponent, and no condition on the block of the maximizer excludes it. An extension of cycle gating to games therefore needs a certificate on the cycles created by the response of the opponent, and we are not aware of one.

\end{document}